\documentclass[a4paper, 11pt]{article}
\usepackage[usenames]{xcolor}
\usepackage{xifthen}
\usepackage{comment}
\usepackage{tcolorbox}
\usepackage{relsize}
\usepackage[font=footnotesize]{caption}
\usepackage[normalem]{ulem}
\usepackage{bm}

\def\fontsettingup{2} 

\usepackage{amsmath, amsthm, amssymb}
\usepackage{mathtools,booktabs,enumitem,microtype,xspace}
\usepackage[T1]{fontenc}
\ifthenelse{\fontsettingup = 1}{ \usepackage{eulerpx, eucal, tgpagella}   }{}
\ifthenelse{\fontsettingup = 2}{ \usepackage{mathpazo, tgpagella} }{}

\usepackage{hyperref}
\hypersetup{
  colorlinks=true,
  linkcolor=blue,
  filecolor=magenta,
  urlcolor=cyan,
  citecolor=blue
}

\usepackage[linesnumbered,boxed,ruled,vlined]{algorithm2e}
\DontPrintSemicolon
\usepackage{tikz}
\usepackage[nameinlink,capitalize,noabbrev]{cleveref}
\usepackage{makecell}

\usepackage[a4paper]{geometry}
\newgeometry{
textheight=9in,
textwidth=6.5in,
top=1in,
headheight=14pt,
headsep=25pt,
footskip=30pt
}

\newtheorem{theorem}{Theorem}

\newtheorem*{claim*}{Claim}

\newtheorem{lemma}[theorem]{Lemma}
\newtheorem{proposition}[theorem]{Proposition}
\newtheorem{corollary}[theorem]{Corollary}
\theoremstyle{definition}

\newtheorem{definition}{Definition}
\newtheorem{remark}{Remark}
\newtheorem*{remark*}{Remark}
\theoremstyle{plain}

\theoremstyle{definition}

\ifthenelse{\fontsettingup = 1}{
  \def\*#1{\mathbf{#1}} 
  \def\+#1{\mathcal{#1}} 
  \def\-#1{\mathrm{#1}} 
  \def\^#1{\mathbb{#1}} 
}{}

\ifthenelse{\fontsettingup = 2}{
  \def\*#1{\boldsymbol{#1}} 
  \def\+#1{\mathcal{#1}} 
  \def\-#1{\mathrm{#1}} 
  \def\^#1{\mathbb{#1}} 
}{}

\def\oPr{\mathbf{Pr}}
\renewcommand{\Pr}[2][]{ \ifthenelse{\isempty{#1}}
  {\oPr\left[#2\right]}
  {\oPr_{#1}\left[#2\right]} } 

\def\oE{\mathbb{E}}
\newcommand{\E}[2][]{ \ifthenelse{\isempty{#1}}
  {\oE\left[#2\right]}
  {\oE_{#1}\left[#2\right]} }

\DeclareMathOperator*{\oVar}{\mathbf{Var}}
\newcommand{\Var}[2][]{ \ifthenelse{\isempty{#1}}
  {\oVar\left[#2\right]}
  {\oVar_{#1}\left[#2\right]} }

\def\oEnt{\mathbf{Ent}}
\newcommand{\Ent}[2][]{ \ifthenelse{\isempty{#1}}
  {\oEnt\left[#2\right]}
  {\oEnt_{#1}\left[#2\right]} }

\renewcommand{\epsilon}{\varepsilon}

\newcommand{\norm}[1]{\left\Vert#1\right\Vert}
\newcommand{\set}[1]{\left\{#1\right\}}
 \newcommand{\eps}{\varepsilon}

\let\epsilon=\varepsilon

\newcommand{\del}{\delta}
\newcommand{\Q}{\mathcal Q}
\newcommand{\Prb}{\mathbb P}
\newcommand{\polylog}{\operatorname{polylog}}
\newcommand{\herdisc}{\operatorname{herdisc}}
\newcommand{\disc}{\operatorname{disc}}

\newcommand{\Lap}{\operatorname{Lap}}
\newcommand{\Normal}{\mathcal N}
\newcommand{\os}{\operatorname{os}}
\newcommand{\ST}{\operatorname{ST}}
\newcommand{\Med}{\operatorname{Med}}

\newcommand{\R}{\mathbb R}

\title{\textbf{A Recursive Edge Decomposition Framework for Private Distance Estimation and Beyond}}
\author{Chenglin Fan\footnotemark[1] \and Jingcheng Liu\footnotemark[2] \and Zongrui Zou\footnotemark[2]}

\footnotetext[1]{Seoul National University. Email: \texttt{fanchenglin@gmail.com}}
\footnotetext[2]{Nanjing University. Emails: \texttt{liu@nju.edu.cn, zou.zongrui@smail.nju.edu.cn}}
\date{}

\begin{document}

\maketitle
\thispagestyle{empty}

\begin{abstract}
We study private shortest-path distance estimation in graphs with a public topology and private edge weights under single-edge adjacency. Improving the best-known $\widetilde O(\sqrt n/\eps)$ purely additive bound, we propose polynomial-time $(\eps,\del)$-differentially private algorithms for all-pairs shortest-path distances (APSD) that achieve simultaneous purely additive error $n^{1/3+o(1)}/\eps$ on general graphs and $n^{1/4+o(1)}/\eps$ on planar graphs. Our bounds require no upper bound on the edge weights, and our planar exponent matches the $\widetilde\Omega(n^{1/4})$ lower bound, determining the optimal polynomial exponent for planar private APSD up to subpolynomial factors.

The key ingredient underlying both results is a new mechanism that releases all pairwise distances among any $h$ public terminals in a host graph with $h^{1/2+o(1)}/\eps$ error; combining this terminal mechanism with shortcut sampling and recursive planar separators yields our two APSD bounds. Furthermore, we extend this approach into a general recursive release framework for \emph{edge-decomposable} graph optimization values. By privately covering edges that influence many queries, certifying a low-sensitivity residual correction and recursively releasing the contracted child workload, our framework answers any workload of arity-$k$ queries on graph distance queries over $h$ terminals with simultaneous error $h^{(k-1)/2+o(1)}/\eps$ for fixed $k$. As downstream applications, we obtain private mechanisms for several other distance problems beyond shortest-distance queries, including releasing all $k$-terminal Steiner-tree values and all $k$-client $p$-median values, improving upon direct Gaussian perturbation by a factor of $h^{1/2 - o(1)}$.
\end{abstract}
\newpage
\pagenumbering{arabic}
\section{Introduction}

Graph structured data serves as a foundational backbone of modern data analysis, modeling complex relational structures across social networks, financial transaction systems, communication backbones, and urban transportation infrastructures. However, the utility of graph analytics comes hand in hand with privacy risks, as the underlying networks often encode highly sensitive individual interactions, private personal attributes, or confidential operational metrics. As a mathematical framework, differential privacy (DP) \cite{dwork2006calibrating,dwork2014algorithmic} has emerged as the \emph{de facto} standard for privacy-preserving data analysis. Parameterized by privacy budgets $\eps > 0$ and $\del \in [0, 1)$, a randomized mechanism $\mathcal M$ is $(\eps, \del)$-differentially private if for any two ``neighboring'' graphs $G$ and $G'$ and any measurable subset of outputs $A$,
\[
  \mathbf{Pr}[\mathcal M(G) \in A] \le e^{\eps}\mathbf{Pr}[\mathcal M(G') \in A] + \del.
\]
When $\del = 0$, the mechanism preserves pure differential privacy; when $\del > 0$, it satisfies approximate differential privacy. In the context of graph data analysis, the specific notion of ``neighboring'' graphs plays a crucial role in determining what structural or numerical information is protected.

Over the past decade, \emph{differentially private graph analysis} has been studied extensively for various fundamental problems, including approximating cut values~\cite{gupta2012iterative,upadhyay2013random,arora2019differentially,eliavs2020differentially,dalirrooyfard2023nearly,liu2024optimal,zou2025almost,aamandbreaking, fan2026private}, releasing degree distributions and subgraph counts (such as triangles and $k$-stars)~\cite{nissim2007smooth,karwa2011private,blocki2013differentially,kasiviswanathan2013analyzing,day2016publishing, imola2022differentially, raskhodnikova2026local}, private graph clustering or community detection~\cite{bun2021differentially, DBLP:conf/nips/Cohen-AddadFLMN22, DBLP:conf/icml/ImolaEMCM23, cohen2022scalable, deng2025price, zoudifferentially}, and densest subgraph discovery \cite{nguyen2021differentially,dinitz2025almost}.

Besides these tasks, private estimation of all-pairs shortest-path distances (APSD) has also received considerable attention in the literature~\cite{sealfon2016shortest,fan2022breaking,FanLiLi2022APSD,ChenNarayananXu2022,ChenEtAl2023APSD,deng2023differentially,BodwinEtAl2024,DinitzEtAl2025}. Consider, for instance, a real-time urban navigation platform. The road network $G=(V,E)$, which represents intersections and road segments, is static and publicly available. In contrast, the edge weight $w_e$ on a road segment $e$ reflects real-time traffic congestion or travel delay, which is aggregated from the GPS trajectories and presence of individual commuters currently traversing that road (where a larger number of commuters leads to heavier congestion and higher traversal cost). Releasing exact shortest-path travel times across the network without protection could allow an adversary to infer whether a specific individual or vehicle traversed a particular road segment at a given time. Therefore, the underlying network topology is publicly known, whereas the weights on the edges encode sensitive, dynamic user information.

Sealfon~\cite{sealfon2016shortest} first formalized such public-topology model for private distance estimation, where the input consists of a \textit{public} undirected graph $G=(V,E)$ with $n=|V|$ vertices and $m=|E|$ edges, paired with a private non-negative edge-weight vector $w \in \R_{\ge 0}^E$. Two weight vectors $w, w' \in \R_{\ge 0}^E$ are defined to be \emph{neighboring} (denoted $w \sim w'$) if they differ in the weight of at most one edge by at most $1$. Namely, $\|w - w'\|_0 \le 1$ and $\|w - w'\|_1 \le 1$, capturing the impact of a single user entering or leaving a network link. Given $G = (V,E, w)$, the private APSD problem asks for a randomized mechanism that releases a collection of distance estimates $\{\widehat d(u,v)\}_{u,v \in V}$ minimizing the worst-case simultaneous ($\ell_\infty$) additive error:
\[
  \max_{u,v \in V} \bigl|\widehat d(u,v) - d_w(u,v)\bigr|,
\]
where $d_w(u,v)$ is the true shortest distance between $u$ and $v$ in $G$ (we also write $d(u,v)$ if $w$ is clear from the context). 

Following this formalization, Sealfon~\cite{sealfon2016shortest} shows that simple input perturbation (adding independent Laplace noise to each edge weight) achieves $\widetilde O(n/\eps)$ additive error. Later, Fan et al.~\cite{FanLiLi2022APSD} and Chen et al.~\cite{ChenNarayananXu2022, ChenEtAl2023APSD} broke the linear barrier on general graphs and achieved $\widetilde{O}(\sqrt{n}/\varepsilon)$ additive error. Their algorithms rely on a random shortcutting scheme: by sampling a public set of $h$ vertices as \textit{terminals} to serve as shortcuts, after fixing one shortest path per pair before sampling, with high probability each long path in this family can be decomposed into bounded-hop prefix/suffix segments of $\widetilde{O}(n/h)$ edges, which contributes at most $\widetilde{O}(n/(h\varepsilon))$ edge-perturbation error. Combined with privately releasing terminal-to-terminal distances in such a shortcut set, this scheme gives $\widetilde{O}(\sqrt{n}/\varepsilon)$ error on private APSD estimation.


Such a shortcut scheme does not really utilize the public graph topology. More recently, Dinitz, Fan, Liu, Upadhyay, and Zou~\cite{DinitzEtAl2025} developed a separator-based mechanism for planar graphs that achieves $\widetilde{O}((nW)^{1/3}/\varepsilon^{2/3})$ error when edge weights are bounded by $W$; yet, without a weight bound, exploiting a separator still requires releasing distances measured in the surrounding graph, failing to break the $\widetilde{O}(\sqrt{n}/\varepsilon)$ bound.

A revealing benchmark comes from the simpler setting where the shortest paths are \emph{publicly fixed} in advance. In this public-path regime, estimating all-pairs distances reduces to answering a fixed family of linear path queries, which admits an optimal additive error of $\widetilde\Theta(n^{1/4})$ (via the upper bound of Deng et al.~\cite{deng2023differentially} and the discrepancy lower bound of Bodwin et al.~\cite{BodwinEtAl2024}). In private APSD, however, the private edge weights govern both the shortest-path topologies and their lengths. While the same discrepancy constructions still imply an $\widetilde\Omega(n^{1/4})$ lower bound even on planar graphs, prior algorithms stalled at $\widetilde O(\sqrt{n}/\eps)$, leaving a wide polynomial gap between the public-path benchmark and private-path upper bounds. This raises a natural question:
\begin{quote}
\centering
\emph{How much additional error is incurred in privately estimating all-pair distances when the shortest paths themselves depend on private edge weights (i.e., paths are private information)?}
\end{quote}

In this paper, we resolve this question for planar graphs and substantially narrow the gap for general graphs. Specifically, we give polynomial-time $(\eps,\del)$-DP algorithms under our single-edge adjacency with purely additive error $n^{1/3+o(1)}/\eps$ on general graphs and $n^{1/4+o(1)}/\eps$ on planar graphs. For constant privacy parameters, the planar result matches both the lower-bound exponent (\cite{BodwinEtAl2024}) and the public-path benchmark up to subpolynomial factors, while the general-graph gap narrows to exponents between $1/4$ and $1/3$. This confirms that not knowing the shortest paths \textbf{does not} intrinsically increase the hardness of private APSD, at least for planar graphs.

Our new technical ingredient underlying both results is a better mechanism for \emph{private terminal distance estimation}: given a public subset of $h$ terminals $T \subseteq V$ in an $n$-vertex host graph $G$, we simultaneously release all pairwise shortest-path distances among $T$ (measured in the full graph $G$) with \emph{optimal}\footnote{The hard path systems of~\cite[Section~6.1]{BodwinEtAl2026Full} have $h=\widetilde\Theta(\sqrt N)$ terminal endpoints in an $N$-vertex host. The reduction of~\cite[Lemma~4.1]{ChenEtAl2023APSD} uses only these endpoint pairs, yielding terminal error $\widetilde\Omega(\sqrt h)$ for constant privacy parameters.} additive error $h^{1/2+o(1)}/\eps$, improving upon the $\widetilde O(h/\eps)$ Gaussian perturbation baseline by nearly a quadratic factor. Achieving $o(h/\eps)$ error for $h$ terminals in a much larger host graph ($n \gg h$) faces a several obstacles: a shortest path between two terminals can traverse $\Omega(n)$ non-terminal vertices in $V \setminus T$ (ruling out hop-bounded recursion), and a single bottleneck ``bridge'' edge can lie on $\Theta(h^2)$ terminal shortest paths, making the worst-case $\ell_2$-sensitivity $\Theta(h)$. Our core insight is that whenever an edge $e$ influences many terminal pairs, releasing the $2h$ distances from $T$ to the two endpoints of $e$ already suffices to reconstruct those pairwise distances with $\ell_2$-sensitivity only $O(\sqrt h)$. By combining a private edge-covering procedure (via the Exponential Mechanism) with a residual correction step (via Propose-Test-Release) and applying this reduction recursively across $O(\sqrt{\log h})$ layers, we reduce the host-graph dependence of the error to a $\polylog(m)$ factor and attain the $h^{1/2+o(1)}/\eps$ terminal bound.

Further, we show that such recursive terminal mechanism extends naturally to a general framework for releasing a broad class of graph optimization objectives, which we formulate as \emph{edge-decomposable distance and optimization estimation problems}. We instantiate this framework on two classic downstream applications beyond APSD: releasing all \emph{Steiner-tree values} on subsets of at most $k$ terminals, and releasing all \emph{$p$-median facility location values} on $k$ public clients, even when Steiner points and open facilities are allowed to lie anywhere in the $n$-vertex host graph.

\textbf{Concurrent Work.} During the preparation of this manuscript, we became aware of independent and concurrent work by Chengyuan Deng, who independently obtained the $n^{1/3+o(1)}$ additive error algorithm for privately estimating APSD on general graphs. To the best of our knowledge, his techniques differ from ours. We thank him for sharing his results and for the friendly communication.

\subsection{Our results}

Here, we first introduce the notion of \textit{edge-decomposable} graph optimization problems, which encompasses the shortest-distance problem, along with our general guarantee for privately releasing optimal values of such problems. We then show how this result applies directly to private pairwise distance estimation and other graph distance problems. The notation $\widetilde O$ suppresses factors polylogarithmic in $m,n,1/\del,1/\beta$; shorthand $h^{a+o(1)}/\eps$ retains such factors in addition to $(h^a/\eps)\exp(O(\sqrt{\log(h+2)}))$. Throughout this section, recall that we use the single-edge privacy notion of Definition~\ref{def:edge-privacy}, rather than the stronger $\ell_1$ guarantee: two graphs $G = ([n],E,w)$ and $G' = ([n], E,w')$ are neighboring if and only if they share the same edge set $E$ (since $E$ is public) and differ in the weight of only one edge by at most one. That is, $\|w-w'\|_1\leq 1$ and $\|w-w'\|_0 \leq 1$.

\paragraph{A generic release lemma.}
Fix an integer $k\ge2$, representing the maximum number of terminals (arity) in a query. 
A query is specified by an ordered tuple of terminals $S=(s_1,\ldots,s_r)\in V^r$ with $1\le r\le k$. 
In our framework, each valid query $S$ publicly determines a finite collection $\mathcal P(S)$ of feasible structures in $G=(V,E)$ (such as paths or trees connecting the terminals in $S$), where each candidate $P\in\mathcal P(S)$ defines a linear combination of the edge weights with bounded integer coefficients $\nu_e(P)\in \mathbb{N}$. 
Given the private weight vector $w\in\mathbb R_{\ge0}^E$, the ground-truth query value $F_w(S)$ is simply the minimum over all linear combinations in $\mathcal P(S)$:
\[
  F_w(S)=\min_{P\in\mathcal P(S)}\sum_{e\in E}\nu_e(P)w_e.
\]
To capture the influence of an individual edge $e\in E$, we write $F_w^{\neg e}(S)$ as the minimum over all candidates in $\mathcal P(S)$ that do not use $e$ (i.e., restricted to $P\in\mathcal P(S)$ with $\nu_e(P)=0$, with $\min\varnothing=+\infty$).

We say that a query {family} is \emph{edge-decomposable} if routing each query $S$ through any candidate edge $e=ab$ reduces it to two smaller subproblems that exactly recover $F_w(S)$ whenever $e$ is indispensable\footnote{For example, in the APSD problem, each query $S = (s,t)$ asks for the shortest distance between $s$ and $t$; then $e$ is indispensable if every shortest path between $s$ and $t$ passes through $e$.}. More formally, for each nonconstant query $S$ and edge $e=ab$, let $\mathcal D_e(S)$ be a public collection of subproblem pairs $(S'_1, S'_2)$ separated by $e$, where each pair is formed by splitting the terminals of $S$ into two nonempty parts $S_1, S_2$ and attaching the endpoints $a$ and $b$ (i.e., $S'_1 = S_1\circ a$ and $S'_2 = b\circ S_2$, or vice versa). Defining 
\[
  H_e(S;w)=\min_{(S'_1,S'_2)\in\mathcal D_e(S)}\bigl(F_w(S'_1)+w_e+F_w(S'_2)\bigr),
\]
we require the following edge-decomposition conditions:
\begin{equation}\label{eq:intro-decomposition}
  H_e(S;w)\ge F_w(S),\qquad
  F_w^{\neg e}(S)>F_w(S)\ \Longrightarrow\ H_e(S;w)=F_w(S).
\end{equation}
In words, \eqref{eq:intro-decomposition} states that stitching child solutions across $e$ never underestimates the true optimum ($H_e(S;w)\ge F_w(S)$), and achieves \emph{exact lossless decomposition} ($H_e(S;w)=F_w(S)$) whenever edge $e$ is critical to $S$ ($F_w^{\neg e}(S)>F_w(S)$). We refer the reader to Definition~\ref{def:edge-decomposable} for a more formal statement.

\begin{theorem}[Private release of edge-decomposable queries, Section~\ref{app:general-proof}]
\label{lem:general-release}
Suppose a query family of maximum arity $k \ge 2$ satisfies the edge-decomposition conditions in~\eqref{eq:intro-decomposition} (formally defined in Definition~\ref{def:edge-decomposable}), where $F_w(S)$ and $\mathcal D_e(S)$ can be evaluated in polynomial time.
Let $U\subseteq V$ be any public set of $|U|=h\ge2$ candidate terminals, and let $\mathcal Q = \bigcup_{r=1}^k U^r$ be the query workload over $U$.
For any $0 < \eps \le 1$ and $0 < \del, \beta < 1/2$, there is a polynomial-time $(\eps,\del)$-weight level differentially private mechanism that outputs estimates $(\widehat F(S))_{S\in\mathcal Q}$ satisfying, with probability at least $1-\beta$,
\begin{equation}\label{eq:general-error}
  \max_{S\in\mathcal Q} \bigl|\widehat F(S) - F_w(S)\bigr|
  \le
  \mathcal E_k(h;\eps,\del,\beta)
  :=
  \frac{h^{(k-1)/2}}{\eps}
  \exp\!\bigl(O_k(\sqrt{\log(h+2)})\bigr)
  \polylog\!\left(m,h,\frac1\del,\frac1\beta\right).
\end{equation}
\end{theorem}

\paragraph{Application 1: terminal distances and APSD.}
The shortest distance problem satisfies \eqref{eq:intro-decomposition} with $k=2$: if an edge $e = \{a,b\}$ appears in the shortest path between $s$ and $t$, then we naturally have:
$$d(s,t) = \min \{d(s,a) + w_e +d(b,t), d(s,b) + w_e +d(a,t)\}.$$ Therefore, we directly have the following corollary:
\begin{corollary}[Private terminal distances; informal version of Lemma~\ref{lem:terminal-list}]\label{thm:intro-terminal}
Let $T\subseteq V$ be a public set of $h\ge2$ terminals in a public-topology graph. There is a polynomial-time $(\eps,\del)$-DP mechanism
releasing every distance (measured in the full graph) among them with simultaneous additive error
\[
 \mathcal E_2(h;\eps,\del,\beta)
 =
 \frac{\sqrt h}{\eps}
 \exp\!\bigl(O(\sqrt{\log(h+2)})\bigr)
 \polylog\!\left(m,h,\frac1\del,\frac1\beta\right) = \frac{h^{1/2+o(1)}}{\eps}\polylog\!\left(m,\frac1\del,\frac1\beta\right).
\]
\end{corollary}

Note that directly applying the Gaussian mechanism to the $\Theta(h^2)$ pairwise distances incurs $\widetilde O(h/\eps)$ additive error. By reducing this error to $h^{1/2+o(1)}/\eps$, Corollary~\ref{thm:intro-terminal} serves as a key subroutine for full all-pairs shortest-path distance estimation: when combined with random shortcutting and recursive separator decompositions, it improves the best-known $\widetilde O(\sqrt n/\eps)$ purely additive bound on both general graphs and planar graphs under single-edge adjacency, yielding the following two results.

\begin{theorem}[General-graph APSD]\label{thm:intro-general}
Fix any $0<\eps,\delta<1$, $0<\beta<1/2$. Every connected $n$-vertex public-topology graph with nonnegative private weights
admits a polynomial-time $(\eps,\del)$-DP APSD mechanism with error
\[
 \frac{n^{1/3}}{\eps}
 \exp\!\bigl(O(\sqrt{\log(n+2)})\bigr)
 \polylog\!\left(m,n,\frac1\del,\frac1\beta\right).
\]
\end{theorem}

\begin{theorem}[Planar APSD]\label{thm:intro-planar-upper}
Fix any $0<\eps,\delta<1$, $0<\beta<1/2$. Every connected $n$-vertex planar public-topology graph with nonnegative private
weights admits a polynomial-time $(\eps,\del)$-DP APSD mechanism with error
\[
 \frac{n^{1/4}}{\eps}
 \exp\!\bigl(O(\sqrt{\log(n+2)})\bigr)
 \polylog\!\left(n,\frac1\del,\frac1\beta\right).
\]
\end{theorem}

Furthermore, combining the edge-discrepancy construction of Bodwin et al.~\cite{BodwinEtAl2024} with the linear-query lower bound reduction for private algorithms~\cite{muthukrishnan2012optimal}, using the reduction of Chen et al.~\cite[Lemma~4.1]{ChenEtAl2023APSD}, one can show a $\widetilde\Omega(n^{1/4})$ lower bound for constant privacy parameters on answering all-pairs distances in planar graphs under weight-level privacy (see Appendix~\ref{sec:lower} for a formal proof), showing that Theorem~\ref{thm:intro-planar-upper} is tight up to an $n^{o(1)}$ factor.
\vspace{-0.25cm}
\paragraph{Application 2: Steiner-tree values.}
For $S\subseteq V$, we aim to estimate the minimum weight of a tree that contains $S$; let $\ST_w(S)$ denote this minimum value.

\begin{theorem}[Private Steiner-tree values]\label{thm:intro-steiner}
Fix a constant $k\ge2$ and a public set $U$ of $h\ge2$ candidate terminals.
There is a polynomial-time $(\eps,\del)$-DP mechanism simultaneously releasing
$\ST_w(S)$ for every $S\subseteq U$ with $2\le|S|\le k$, with error
$\mathcal E_k(h;\eps,\del,\beta) = O(h^{\frac{k-1}{2} + o(1)}/\epsilon)$.
\end{theorem}

Note that, for the complete workload, direct Gaussian perturbation gives
$\widetilde O_k(h^{k/2}/\eps)$ error as there are $h^k$ queries, so the theorem saves a factor
$h^{1/2-o(1)}$ in the dependence on $h$. 
\vspace{-0.25cm}
\paragraph{Application 3: $p$-median values.}
Fix $k\ge2$ and a public facility budget $1\le p\le k$.
For a nonempty facility set $A\subseteq V$, write
$d_w(v,A)=\min_{a\in A}d_w(v,a)$ for the distance from $v$ to its nearest open facility.
Given a public candidate client set $U \subseteq V$ of size $h \ge 2$ and a client tuple $S=(s_1,\ldots,s_k) \in U^k$ (allowing repeated client locations), the $p$-median value is defined as
\[
 \Med_{p,w}(S)
 :=\min_{\substack{A\subseteq V\\1\le|A|\le p}}
       \sum_{j=1}^k d_w(s_j,A).
\]
Crucially, while the clients $s_1,\ldots,s_k$ are drawn from the size-$h$ subset $U$, the facilities $A$ may be placed anywhere in the full vertex set $V$ (including $V \setminus U$).

\begin{theorem}[Private $p$-median values]\label{thm:intro-median}
Fix a constant $k\geq 2$. For every public $U\subseteq V$ of size $h\ge2$, there is a polynomial-time
$(\eps,\del)$-DP mechanism simultaneously releasing minimum cost $\Med_{p,w}(S)$ for all
$S\in U^k$ with error $\mathcal E_k(h;\eps,\del,\beta) = O(h^{\frac{k-1}{2} + o(1)}/\epsilon)$.
\end{theorem}
Here too the direct Gaussian workload bound is
$\widetilde O_k(h^{k/2}/\eps)$. The decomposition relocates one client across a
selected edge and adds the distance needed to reach it. It preserves the facility
budget so \eqref{eq:intro-decomposition} is satisfied.

Table~\ref{tab:results} summarizes these bounds and the corresponding baselines.
\begin{table}[h]
\centering
\footnotesize
\setlength{\tabcolsep}{3pt}
\begin{tabular}{@{}llll@{}}
\toprule
Workload & Previous & Our bound & Lower bound\\
\midrule
Terminal distances & $\min\{h,n^{1/2}\}$ & $\min\{h^{1/2+o(1)},n^{1/3+o(1)}\}$ & ---\\
General-graph APSD & $n^{1/2}$ \cite{ChenEtAl2023APSD,FanLiLi2022APSD}
 & $n^{1/3+o(1)}$ & $\widetilde\Omega(n^{1/4})$\\
Planar-graph APSD & $n^{1/2}$ \cite{ChenEtAl2023APSD,FanLiLi2022APSD}
 & $n^{1/4+o(1)}$ & $\widetilde\Omega(n^{1/4})$\\
\makecell[l]{Steiner values,\\at most $k$ terminals} & $\min\{h^{k/2},n^{1/2}\}$
 & $\min\{h^{(k-1)/2+o(1)},n^{1/3+o(1)}\}$ & ---\\
\makecell[l]{$p$-median values,\\$k$ clients} & $\min\{h^{k/2},n^{1/2}\}$
 & $\min\{h^{(k-1)/2+o(1)},n^{1/3+o(1)}\}$ & ---\\
\bottomrule
\end{tabular}
\caption{Simultaneous additive error under $(\eps,\del)$-DP, with $k,p$ fixed.
Upper bounds suppress a factor $1/\eps$ and factors polylogarithmic in
$m,n,1/\del,1/\beta$; all displayed upper bounds allow arbitrary nonnegative weights.
Our guarantees use single-edge adjacency; the cited prior APSD bounds satisfy the
stronger $\ell_1$ adjacency. The terminal baseline is direct Gaussian release
or APSD postprocessing; the last two baselines similarly use direct Gaussian
release or prior APSD postprocessing.
For weights at most $W$, the prior planar bound is
$\widetilde O((nW)^{1/3}/\eps^{2/3})$ under single-edge adjacency~\cite{DinitzEtAl2025}.
The listed lower bounds hold for constant privacy and failure parameters
(Appendix~\ref{sec:lower}); no lower bound is tabulated for the other workloads.}
\label{tab:results}
\end{table}

\section{Technical Overview}\label{sec:overview}
Here we give a detailed illustration of the ideas and intuitions that underpin our algorithms and results on private distance estimation. To make the core idea transparent and for ease of reading, we first present this technical overview with a focus on the concrete problem of \emph{private all-pairs shortest-path distance (APSD) estimation} in an $n$-vertex input graph $G=(V,E)$ with public edge set $E$ and private, non-negative edge weights $w \in \mathbb{R}_{\ge0}^E$, in which the goal is to estimate the lengths of shortest distances between ${n\choose 2}$ pairs as accurately as possible while preserving privacy. After that, we extract the core ideas underlying it and extend them to a generic framework for private estimation of a more general class of distance problems on graphs (including the Steiner tree and facility location problems).



\subsection{The \texorpdfstring{$\widetilde O(\sqrt n)$}{O(sqrt n)} barrier in private APSD}\label{sec:overview-bottlenecks}
In this section, we review why existing private all-pairs shortest-path distance techniques under such a public-topology setting stall at error $\widetilde{O}(\sqrt{n}/\varepsilon)$. Here, a private APSD algorithm releases simultaneous estimates $\hat{d}(u,v)$ for the distances $d(u,v)$ of all $\binom{n}{2}$ pairs (i.e., $h = n$) under approximate differential privacy, and the error is measured by the worst-case additive error $\max_{u,v\in[n]} |d(u,v) - \hat{d}(u,v)|$.

The study of private APSD estimation was initiated by Sealfon~\cite{sealfon2016shortest}, who shows a simple baseline that yields $\widetilde{O}(n/\varepsilon)$ error for $(\varepsilon,\delta)$-differential privacy. In particular, adding independent Laplace or Gaussian noise with variance $O(1/\varepsilon^2)$ to each edge weight and clipping at zero ensures differential privacy. A shortest path between two vertices can consist of up to $n-1$ hops, and since the noise is \textit{not} independent of the shortest path, the errors accumulate linearly along the shortest path, resulting in an additive distance error of order $(n-1) \cdot \widetilde{O}(1/\varepsilon) = \widetilde{O}(n/\varepsilon)$. 

Another baseline based on output perturbation also gives the same error bound: each individual distance $d_w(u,v)$ is $1$-Lipschitz under $\ell_1$ edge changes (Lemma~\ref{lem:distance-lip}). In the worst case, perturbing $w_e$ by $1$ could alter the distances of $\Theta(n^2)$ pairs by $1$ (consider a ``bottleneck bridge'' edge $e$ that bisects the graph into two components of size $n/2$). Consequently, the $\ell_2$-sensitivity of the full $\Theta(n^2)$-dimensional distance vector is
\[
  \Delta_2 = \sqrt{\sum_{u,v} \bigl|d_w(u,v) - d_{w'}(u,v)\bigr|^2} = \sqrt{\Theta(n^2) \cdot 1^2} = \Theta(n).
\]
Adding Gaussian noise $\mathcal{N}(0, \sigma^2 I)$ directly to each $d(u,v)$ requires $\sigma \approx \Delta_2/\varepsilon = \Theta(n/\varepsilon)$, again leading to $\widetilde{O}(n/\varepsilon)$ error.

\paragraph{Beating baseline by a short-cut trick and its $\widetilde O(\sqrt n/\eps)$ barrier.}
To break the $O(n)$ barrier, prior state-of-the-art algorithms \cite{ChenEtAl2023APSD,FanLiLi2022APSD,ChenNarayananXu2022} deploy a simple \emph{hop-set decomposition} on shortest paths. The core idea is to sample a public, uniformly random subset of vertices $T \subseteq V$ of size $|T|$ as \textit{terminals}, after fixing one canonical shortest path per pair before sampling. With high probability, every path in this fixed family with more than $R = \widetilde \Theta(n/|T|)$ edges intersects $T$ within its first and last $R$ vertices. This decomposition naturally partitions these paths into bounded-hop and terminal-to-terminal segments. Specifically, for any pair $u,v \in V$:

  \underline{\textit{Short paths ($\le R$ hops)}}: If a shortest $u$--$v$ path uses at most $R$ edges, its length can be estimated directly by bounding the number of noise added, which accumulates an additive error of at most $R \cdot \widetilde O(1/\eps) = \widetilde O(\frac{n}{|T|\eps})$.
  
 \underline{\textit{Long paths ($> R$ hops)}}: If the fixed shortest path contains more than $R$ hops, with high probability, it hits at least one terminal among its first $R$ vertices and its last $R$ vertices. Letting $x,y \in T$ be respectively the first and last terminals on this path, within $R$ hops of $u$ and $v$, subpath optimality allows us to decompose the distance exactly as:
  \begin{equation}\label{eq:landmark-decomposition}
    d(u,v) = \min_{\substack{x \in T:\, h_G(u,x) \le R \\ y \in T:\, h_G(y,v) \le R}} \bigl\{ d_R(u,x) + d(x,y) + d_R(y,v) \bigr\},
  \end{equation}
  where $h_G$ denotes the unweighted hop distance, and $d_R$ denotes the shortest-path distance restricted to paths with at most $R$ edges. In this decomposition, the two terminal legs $u \leadsto x$ and $y \leadsto v$ use at most $R$ edges each, so their estimation via edge-level noise incurs error $2R \cdot \widetilde O(1/\eps) = \widetilde O(\frac{n}{|T|\eps})$. The middle segment $d(x,y)$ represents an exact shortest-path distance between two vertices in the terminal set $T$. Because there are only $|T| \times |T|$ such pairs, privately releasing all pairwise terminal distances via direct Gaussian perturbation incurs an $\ell_2$-sensitivity of $\Theta(|T|)$, yielding an error of $\widetilde O(|T|/\eps)$. Combining the two sources of error, the overall distance estimate satisfies
\begin{equation}\label{eq:apsd-error-with-short-cut}
  \text{APSD Error} \le \widetilde O\left( \frac{n}{|T|\eps} + \frac{|T|}{\eps} \right).
\end{equation}
Balancing the bounded-hop endpoint error against the terminal release error by setting $|T| = \Theta(\sqrt n)$ optimizes the bound, which gives the $\widetilde O(\sqrt n/\eps)$ bound for this instantiation.

More recently, Dinitz, Fan, Liu, Upadhyay, and Zou~\cite{DinitzEtAl2025} explored a more involved separator-based decomposition based on the graph topology. For special graph structures such as planar graphs, they achieved $\widetilde O((nW)^{1/3}/\varepsilon^{2/3})$ error for private APSD when edge weights are at most $W$. Without a weight bound, their separator mechanism gives $\widetilde O(\sqrt n/\varepsilon)$ error on planar graphs.

\subsection{A better private estimation for shortcut terminals}\label{sec:overview-terminals}

The core bottleneck in the shortcut approach described in Section~\ref{sec:overview-bottlenecks} is that directly privatizing distances among the $h = |T|$ designated terminals has been constrained by an $\widetilde O(h/\eps)$ barrier, which arises from adding Gaussian noise across all $\binom{h}{2}$ pairs. If one could achieve $\widetilde O(\sqrt h/\eps)$ error on $h$ terminals, plugging this guarantee into the two-level reduction would yield an overall error of $\frac{1}{\eps}(\frac{n}{|T|} + \sqrt{|T|})$, which balances at $|T| = n^{2/3}$ to achieve $n^{1/3+o(1)}/\eps$ purely additive APSD error. 

However, achieving purely additive $o(h)/\eps$ error with only polylogarithmic host dependence has been an open challenge; the previous bound is $\widetilde O(\min\{h,\sqrt n\}/\eps)$, from direct release for the $S$-pair problem~\cite[Corollary~18]{GhaziEtAl2022APSD} or APSD postprocessing. First, in the worst case, a single edge can lie on $\Theta(h^2)$ terminal shortest paths, meaning that modifying its weight alters $\Theta(h^2)$ terminal distances simultaneously; the $\ell_2$-sensitivity of the terminal distance vector thus remains $\Theta(h)$, incurring $\widetilde O(h/\eps)$ Gaussian noise. Second, one cannot simply apply this shortcut reduction recursively inside the $h$ terminals. The obstacle is spatial: the shortest path between two terminals can walk through $\Theta(n)$ non-terminal intermediate vertices in $V \setminus L$. Because the unweighted hop count between terminals is not bounded by $h$, any hop-bounded approximation would instead scale with $n$ rather than $h$.

Therefore, to overcome this, we need to design a mechanism for estimating distances between ${h\choose 2}$ terminals whose error depends polynomially on the terminal count and only polylogarithmically on $m$, without depending on the hop lengths of the paths in the host graph.

We are now ready to illustrate the core intuition behind our approach. Recall that the primary obstacle for direct Gaussian perturbation is the presence of an extreme bottleneck: a critical ``bridge'' edge $e^*$ that serves as an indispensable passage lying on the shortest paths between $\Theta(h^2)$ terminal pairs. Crucially, such an extreme case itself suggests an better solution: privately computing the distances from all $h$ terminals to both endpoints of $e^*$ (alongside the private weight of $e^*$) requires answering only $2h = O(h)$ queries of unit sensitivity, which carries an $\ell_2$-sensitivity of only $\Delta_2 = O(\sqrt{h})$. Because the shortest paths between these terminals traverse $e^*$, these $O(h)$ intermediate distances already suffice to reconstruct as many as $\Theta(h^2)$ pairwise distances. Consequently, by adding Gaussian noise solely into those intermediate distance queries, the final additive error across $\Theta(h^2)$ terminal queries is reduced to only $\widetilde O(\sqrt{h}/\eps)$. Therefore, it inspires that we can first release distances related to some highly influential edges, and handle the residual queries so that each edge influences only a few of them.

\subsubsection{An $O(h^{3/4})$ error warm-up.} 
Here, we formalize the intuition mentioned above and introduce a private mechanism for answering all-pairs distances between $h$ terminals on a $n$-vertex ($n>h$) host graph with only $O(h^{3/4})$ error, as a warm-up\footnote{Note that plugging this error into the shortcut trick and rebalancing parameters by choosing the shortcut size $h = n^{4/7}$ in \eqref{eq:apsd-error-with-short-cut} already yields an $O(n^{3/7})$ error for private APSD on $n$-vertex graphs, breaking the $\sqrt{n}$ barrier.}. In particular, we develop a two-phase mechanism. In the first phase, we use the exponential mechanism with a greedy strategy to identify as many edges with large influence as possible, and release distances queries related to them separately; in the second phase, we privately release a truncated residual correction for all queries, with smaller Gaussian noise because each edge influences only a few active coordinates. We also combine this with a propose-test-release framework~\cite{dwork2009differential} to ensure that the sensitivity used for calibrating the noise is safely estimated.

Formally, for any directed edge traversal $e=ab$ and any terminal pair $i=(s,t)$, consider the candidate walk that routes from $s$ to $a$, traverses edge $e$, and routes from $b$ to $t$. Define the \emph{edge surrogate} and its \emph{surrogate gap}:
\begin{equation}\label{eq:overview-gap}
  H_e(s,t) := \min\bigl\{ d(s,a) + w_e + d(b,t),\; d(s,b) + w_e + d(a,t) \bigr\}, \qquad
  g_e(s,t) := H_e(s,t) - d(s,t).
\end{equation}
Because $H_e(s,t)$ corresponds to a valid $s$--$t$ walk, the gap $g_e(s,t) \ge 0$ always. Let $\mathcal Q$ be the current workload of $q$ terminal queries (initially $q = \binom{h}{2}$). We seek a small bundle of edges $B \subseteq E$ such that the surrogate upper bound in terms of $B$ is already a good estimate for a large fraction of distance queries, that is, if we define
\[
  H_B(s,t) := \min_{e \in B} H_e(s,t), \qquad a_B(s,t) := H_B(s,t) - d(s,t) = \min_{e\in B} g_e(s,t),
\]
then we hope that $a_B(s,t)$ is small for as many pairs $(s,t)\in {[h]\choose 2}$ as possible, so that we can use the estimate $H_e$ for these pairs instead of the original distance queries, which have lower sensitivity.

Now, suppose neighboring inputs $w,w'$ differ at edge $e$ and $w_e<w'_e$. If $d_w(s,t)\ne d_{w'}(s,t)$, then \emph{every} optimal $s$--$t$ path under $w$ must traverse $e$. Thus $H_e(s,t;w)=d_w(s,t)$, and Lemma~\ref{gen:lem:influence} gives
\[
  d_w(s,t)\ne d_{w'}(s,t)\quad\Longrightarrow\quad g_e(s,t;w)=0,\quad g_e(s,t;w')=O(1).
\]
Consequently, if $g_e(s,t)$ is larger than some constant (to ensure that $g_e(s,t)$ remains positive after editing the weight of $e$), then changing the weight $w_e$ to $w'_e$ does not affect $d(s,t)$ at all.
This provides our fundamental bridge between differential privacy and graph geometry:
\begin{center}
\emph{An edge can contribute to the sensitivity of query $(s,t)$ only if its surrogate gap $g_e(s,t)$ is close to zero.}
\end{center}
This inspires another direction for us: besides making $a_B(s,t)$ small enough, we can ensure that, for each edge $e$, only a few queries have both large $a_B(s,t)$ and small $g_e(s,t)$. 

Following the above logic, there is a clear strategy for selecting the bundle set $B$: greedily select edges with small gap $g_e$ to cover these distance queries, leaving some pairs uncovered by $B$. These pairs remain sensitive, but we will ensure that no single edge influences more than $C$ of them. Based on this, we define the \emph{marginal gain} of adding edge $e$ to the existing bundle $B$ for query $S = \{s,t\}$:
\[
  \mathrm{gain}_e(S) := \min\bigl\{ a_B(S) - T,\; T - g_e(S) \bigr\},
\]
where $T$ is a public threshold. Observe that $\mathrm{gain}_e(S) > 0$ if and only if:
\begin{enumerate}[label=(\roman*),noitemsep]
  \item $a_B(S) > T$: query $S$ is currently poorly covered by $B$ (its gap exceeds $T$); and
  \item $g_e(S) < T$: edge $e$ covers $S$ well (its individual gap is below $T$).
\end{enumerate}
Let $C \ge 1$ be a target \emph{influence budget} to be determined, fix $w\in \mathbb{R}^E$, to greedily capture edges that resolve many queries, we evaluate candidate edge $e \in E \setminus B$ via an \emph{order-statistic score}:
\begin{equation}\label{eq:overview-score}
  s_e(B) := \tfrac14\,\os_{C+1}^{\downarrow} \left( \bigl( \mathrm{gain}_e(S) \bigr)_{S \in \mathcal Q} \right),
\end{equation}
where $\os_{C+1}^{\downarrow}(\cdot)$ means the $(C+1)$-th largest value in the given set. We have following observations:
\begin{enumerate}
    \item  If $s_e(B; w) > 0$, there are at least $C+1$ distinct queries for which $\mathrm{gain}_e(S) > 0$. For these queries, $g_e(S) < T$. Adding $e$ to $B$ simultaneously drops $a_B(S)$ for all these $C+1$ queries below the threshold $T$, since $a_{B\cup \{e\}}(S) \leq g_e(S)$.
    \item If we repeatedly add an edge $e$ with $s_e(B; w) > 0$ to the bundle $B$, then each time the bundle covers $C+1$ more queries (the bundle covers $S = \{s,t\}$ means that $a_B(S) \leq T$), so $\mathrm{gain}_e(S)$ becomes nonpositive for any edge $e \in E\backslash B$. Thus we can choose at most $\lfloor q/(C+1) \rfloor$ edges to make $s_e(B; w) \leq 0$ for any remaining edge.
\end{enumerate}

After obtaining such a bundle $B$ with size $|B| \le O(q/C)$, every remaining edge satisfies $s_e(B; w) \le 0$. Crucially, by \eqref{eq:overview-score} (the definition of the order-statistic score), this implies that \emph{for every individual edge $e \in E$}, all but at most $C$ queries satisfy:
\[
  a_B(S) \le T \quad \text{or} \quad g_e(S) \ge T.
\]
In words, for each fixed edge $e$, any query $S = \{s,t\}$ outside an exceptional set of size at most $C$ (which may depend on $e$) either has already been well-approximated by the bundle surrogate $H_B(s,t)$ (so that $a_B(s,t) = H_B(s,t) - d(s,t) \le T$,), or is \textit{unaffected} by changes to that edge $e$ (so that $g_e(S) \ge T$, meaning edge $e$ does not lie on or near any shortest path for $S$). Later we will show that these queries can be much easily estimated. 

Next, we discuss the private implementation of such greedy strategy.

\paragraph{Phase 1: Privately covering influential edges via the Exponential Mechanism.}

We simply use the {order-statistic score} defined in \eqref{eq:overview-score} as the scoring function of the exponential mechanism. Each gain has sensitivity at most $4$, and order statistics preserve this bound, so the factor $1/4$ makes $s_e$ sensitivity-$1$. Unlike counting positive gains, this score remains Lipschitz when paths change. Running the exponential mechanism for $r_{\max} \approx q/C$ rounds with target privacy $\eps$ requires allocating per-round privacy $\eps_{\rm round} \approx \eps_{\rm} / \sqrt{q/C}$ by advanced strong composition \cite{dwork2010boosting}. The standard utility bound of the exponential mechanism guarantees that candidate scores differ from the optimum by at most $E_{\rm sel}/4$, where
  \begin{equation}\label{eq:overview-Esel}
    E_{\rm sel} \approx \frac{1}{\eps_{\rm round}} \log |E| \approx \widetilde O\left( \frac{\sqrt{q/C}}{\eps_{}} \right).
  \end{equation}

When the algorithm triggers the stop condition, all unselected edges have score $\le E_{\mathrm{sel}}/4$. Unpacking \eqref{eq:overview-score}, this guarantees that for \emph{every} edge $e \in E$,
\begin{equation}\label{eq:overview-covering-guarantee}
  \bigl| \bigl\{ S \in \mathcal{Q} : a_B(S) > T + E_{\mathrm{sel}} \quad \text{and} \quad g_e(S) < T - E_{\mathrm{sel}} \bigr\} \bigr| \le C.
\end{equation}

\paragraph{Phase 2: Certified residual correction via PTR.}
Suppose we have computed a private upper bound $\overline H$ satisfying $\|\overline H - H_B\|_\infty \le \eta_H$ (e.g., simply by Gaussian mechanism). Because $H_B(S) \ge d(S)$, $\overline H$ is an upper approximation of distance queries $S\in \mathcal{Q}$ up to noise $\eta_H$. To correct the overestimation, we define the \emph{truncated residual}:
\begin{equation}\label{eq:overview-residual}
  c_S(w) := \bigl( \overline H_S - d_w(S) - \tau \bigr)_+,
\end{equation}
where $\tau := T + E_{\rm sel} + \eta_H$ is a conservative buffer threshold. Then we can use the following estimator $$\overline H_S - c_S(w) = \min\{\overline H_S, d_w(S) + \tau\}$$
to recover the distances. Now, consider the $\ell_2$-sensitivity of the residual vector $c(w)$:
\begin{itemize}[leftmargin=*,noitemsep,topsep=2pt]
  \item When an edge weight $w_e$ is modified, coordinate $c_S(w)$ can change only if it is \emph{active} (i.e., $\overline H_S - d_w(S) > \tau$, which implies true gap $a_B(S) > T + E_{\rm sel}$) and {can be influenced by $e$} (i.e., $d_w(S)$ changes if $w_e$ change, which forces $g_e(S) \le O(1) < T - E_{\rm sel}$).
  \item However, by the covering guarantee \eqref{eq:overview-covering-guarantee}, the number of distance queries that can be simultaneously active and influenced by edge $e$ is at most $C$.
\end{itemize}
Thus, the $\ell_2$-sensitivity of the correction vector drops from $\sqrt q$ to $\sqrt C$.

To guarantee differential privacy on \emph{every} input (even when the exponential mechanism selection fails), we do not condition on the utility event \eqref{eq:overview-covering-guarantee}. Instead, we construct an explicit $1$-Lipschitz safety certificate $\mathsf S(w)$ (Lemma~\ref{gen:lem:certificate}) that measures if the $\sqrt C$ sensitivity bound indeed holds. We evaluate $\mathsf S(w)$ via Propose-Test-Release (PTR) \cite{dwork2009differential}: if $\mathsf S(w) + \Lap(1/\eps)$ passes the test, we safely release $c(w) + \mathcal N(0, \sigma_C^2 I)$ with Gaussian noise scaled to $\sigma_C \approx \widetilde O\left( \frac{\sqrt C}{\eps} \right).$
Otherwise, the mechanism aborts with $\bot$, incurring total variation distance at most $\delta$ across unsafe pairs.

\paragraph{Warm-up: The non-recursive single-layer mechanism ($h^{3/4}$ error).}
Here, we summarize our algorithm for privately estimating all-pairs distances between any $h$ terminals in a host graph that first beats the $O(h)$ error benchmark.
\begin{enumerate}[leftmargin=*,noitemsep,topsep=2pt]
  \item Starting with $h$ terminals and $q = \binom{h}{2} \approx h^2$ queries, run Phase 1 to select bundle $B$ of size $|B| \le q/C \approx h^2/C$.
  \item To evaluate the upper bounds $H_B(s,t) = \min_{\{a,b\} \in B} (d(s,a) + w_{ab} + d(b,t))$, we need distances from all $h$ terminals to the endpoints $V(B)$ of the selected edges. This forms a collection of sensitivity-$1$ queries of size
  \[
    q' \le h \cdot |V(B)| \le 2h |B| \le \frac{2h^3}{C}.
  \]
  \item 
  We perturb these $q'$ distances directly using the Gaussian mechanism. Since there are $q'$ queries, direct Gaussian noise has error
  \[
    \text{Error}_{\rm base} \approx \widetilde O\left( \frac{\sqrt{q'}}{\eps} \right) \approx \widetilde O\left( \frac{\sqrt{h^3/C}}{\eps} \right).
  \]
  \item Using these noisy distances and noisy edge weights $\hat{w}_e = w_e + \Lap(1/\eps)$ for every $e\in B$, we reconstruct $H_B$ by $\overline H$ with error $\|\overline H - H_B\|_{\infty} = \eta_H \approx \text{Error}_{\rm base}$. Then run Phase 2 (PTR correction), adding Gaussian noise of scale $\sigma_C \approx \widetilde O(\sqrt C / \eps)$. The total error is the sum of the base error and the correction noise:
\[
  \text{Total Error}\approx \frac{1}{\eps} \left( \sqrt{\frac{h^3}{C}} + \sqrt C \right).
\]
\end{enumerate}
Finally, balancing the two terms requires setting $\sqrt{h^3/C} = \sqrt C \implies C = h^{3/2}$. Substituting this optimal $C$ yields:
\begin{equation}\label{eq:overview-single-layer-bound}
  \text{Total Error} = \widetilde O\left( \frac{\sqrt{h^{3/2}}}{\eps} \right) = {\widetilde O\left( \frac{h^{3/4}}{\eps} \right)}.
\end{equation}
Further, the exponential mechanism selection margin is $E_{\rm sel} \approx \frac{\sqrt{q/C}}{\eps} \approx \frac{\sqrt{h^2 / h^{3/2}}}{\eps} = \frac{h^{1/4}}{\eps}$, which is dominated by $h^{3/4}$. This concludes the $O(h^{3/4})$ error in private terminal distance estimation.

\subsubsection{Recursive contraction to \texorpdfstring{$h^{1/2+o(1)}$}{h\^{}(1/2+o(1))}}\label{sec:overview-recursion}
Recall that in the previous section, after selecting the bundle $B$, when estimating the surrogate upper bounds
\begin{equation}\label{eq:intro_recurse}
    H_e(s,t) := \min\bigl\{ d(s,a) + w_e + d(b,t),\; d(s,b) + w_e + d(a,t) \bigr\}.
\end{equation}

For each edge $e = \{a,b\}\in B$, we simply add Gaussian noise to each \emph{child} distance queries $d(x,y)$, where $x\in T$ is a terminal and $y$ is an endpoint of an edge in $B$. There are at most $2h|B|$ such child queries. However, notice that, such child queries are themselves terminal distance queries on $T\times V(B)$, which immediately invites a recursive architecture: we can feed this contracted child workload $\mathcal{Q}'$ (including distance queries for pairs with one endpoint in $T$ and another in $V(B)$) into the same mechanism.

\paragraph{Geometric workload contraction.}
At recursion layer $j$, let $W_j$ be the current terminal set with $H_j = |W_j|$ (initially $W_0 = T$, $H_0 = h$), and let $q_j$ be the current query count ($q_0 \approx h^2$). By the decomposition in \eqref{eq:intro_recurse} and the fact that $|B_i|\leq q_i/C_i$ , the child workload size is $$q_{j+1} \le 2 H_j |B_j| \le 2 H_j (q_j / C_j).$$
We then set:
\begin{equation}\label{eq:overview-choice-of-C}
  C_j := \Theta(R \cdot H_j).
\end{equation}
With this choice, $q_j \le q_0 R^{-j} \le O(h^2 R^{-j})$. Furthermore, the number of new vertices added to the terminal set across all layers forms a geometric series:
\[
  |W_\infty| - h \le \sum_{j=0}^{D-1} 2|B_j| \le \sum_{j=0}^{D-1} \frac{2q_j}{C_j} \le \sum_{j=0}^{D-1} \frac{2 h^2 R^{-j}}{R \cdot h} \le \frac{2h}{R-1} \le h \quad (\text{for } R \ge 3).
\]
Hence, $H_j \le 2h$ is uniformly bounded across all recursive layers.

\paragraph{Error recurrence and balancing recursion depth to achieve $h^{1/2+o(1)}$.}
At layer $j$, Phase 1 (privately selecting influential edges) and Phase 2 (PTR correction) contribute new additive noise:
\[
  A_j \approx E_{\rm sel} + \sigma_{C_j} \approx \widetilde O\left( \frac{\sqrt{q_j/C_j} + \sqrt{C_j}}{\eps_{\rm layer}} \right) \le \widetilde O\left( \frac{\sqrt{Rh}}{\eps_{\rm layer}} \right).
\]
Now, we examine how errors propagate across layers. Recall that in \eqref{eq:intro_recurse}, each candidate stitches together \emph{two} recursive distance calls. If the child layer $j+1$ returns estimates with error $E_{j+1}$, taking their sum multiplies this error by $2$:
\begin{equation}\label{eq:overview-recurrence}
  E_j \le {2} E_{j+1} + A_j.
\end{equation}
This factor of $2$ comes from adding the worst-case errors of two child estimates from the same recursive call; our analysis does not show that this loss is inherent. Unfolding the recurrence \eqref{eq:overview-recurrence} across $D$ layers down to a direct Gaussian base case yields:
\[
  E_0 \le 2^D \cdot \text{Error}_{\rm base} + \sum_{j=0}^{D-1} 2^j A_j \approx \widetilde O\left( \frac{2^D \sqrt{Rh}}{\eps} \right).
\]
Recursion terminates when $q_D \le C_D \implies h^2 R^{-D} \le R h \implies R^{D+1} \ge h$, so the depth is $D \approx \frac{\log h}{\log R}$. Theretofore, the total error is governed by the product:
\[
  \text{Error} \propto \frac{\sqrt h}{\eps} \cdot \left( 2^{\frac{\log h}{\log R}} \cdot R^{1/2} \right).
\]
By equating the growth rates and setting
\[
  \log R = \Theta(\sqrt{\log h}) \quad \Longrightarrow \quad D = \Theta\left(\frac{\log h}{\sqrt{\log h}}\right) = \Theta(\sqrt{\log h}),
\]
both competing factors become subpolynomial:
\[
  2^D = 2^{O(\sqrt{\log h})} = \exp(O(\sqrt{\log h})) = h^{o(1)}, \qquad
  R^{1/2} = \exp(O(\sqrt{\log h})) = h^{o(1)}.
\]
This yields the final additive error:
\begin{equation}\label{eq:overview-terminal-final}
  \mathcal E_2(h;\eps,\del,\beta) = \frac{\sqrt h}{\eps} \exp(O(\sqrt{\log h})) \polylog(m, h, 1/\delta, 1/\beta) = {\frac{h^{1/2+o(1)}}{\eps}}.
\end{equation}

\subsection{Downstream APSD bounds}\label{sec:overview-apsd-compilers}

With our terminal distance theorem established (Corollary~\ref{thm:intro-terminal}), we use it as the key subroutine to obtain our main private APSD results on the entire graph.
\paragraph{General-graph APSD ($n^{1/3+o(1)}/\eps$).}
Recall that in the shortcut scheme (introduced in Section~\ref{sec:overview-bottlenecks}) we sample $L$ random terminals as a shortcut. Fix one canonical shortest path per pair before sampling. With high probability, every such path exceeding $\widetilde O(n/L)$ hops hits the terminal set near both endpoints, so each long path in this family decomposes into at most two short endpoint legs of $\widetilde O(n/L)$ hops and a middle segment between two terminals. Perturbing each edge weight with $O(1/\eps)$ noise accumulates $\widetilde O(\frac{n}{L\eps})$ error across the endpoint segments, while Corollary~\ref{thm:intro-terminal} releases all pairwise terminal distances ($\text{Error}_{\rm shortcut}(L) $) with error $L^{1/2+o(1)}/\eps$. The overall APSD error is therefore:
\[
  \text{Error}_{\rm general} \le \text{Error}_{\rm shortcut}(L) + \text{Error}_{\rm endpoint} \approx \frac{L^{1/2+o(1)}}{\eps} + \widetilde O\left(\frac{n}{L\eps}\right).
\]
Equating $L^{1/2} = n/L$ yields the optimal choice $L = \lceil n^{2/3} \rceil$, which balances both terms at $n^{1/3+o(1)}/\eps$ and establishes Theorem~\ref{thm:intro-general}.


\paragraph{Planar-graph APSD ($n^{1/4+o(1)}/\eps$).}
Much like the shortcutting scheme for general graphs, our terminal distance mechanism acts as a drop-in replacement to break existing barriers in separator-based frameworks (e.g., Dinitz et al.~\cite{DinitzEtAl2025}), which give $\widetilde O(\sqrt n/\varepsilon)$ error on planar graphs without a weight bound, or $\widetilde O((nW)^{1/3}/\varepsilon^{2/3})$ when edge weights are at most $W$. 

By the planar separator theorem~\cite{LiptonTarjan1979}, a planar graph admits a recursive balanced separator decomposition of depth $O(\log n)$ with separator pieces of size $h = O(\sqrt{n})$. Therefore, instead of randomly sampled shortcuts, the separator vertices serve directly as our structured terminal set. Applying Corollary~\ref{thm:intro-terminal} to release all pairwise distances among these separator boundaries immediately reduces the error to $h^{1/2+o(1)}/\eps = (\sqrt n)^{1/2+o(1)}/\eps = n^{1/4+o(1)}/\eps$. Composing this guarantee across the $O(\log n)$ tree levels preserves the $n^{1/4+o(1)}/\eps$ bound (Theorem~\ref{thm:intro-planar-upper}), matching the lower bound exponent implied by Bodwin et al.\ \cite{BodwinEtAl2024}.
\subsection{The abstract edge-decomposition framework and generalizations}\label{sec:overview-generalization}

Having established our terminal distance engine for pairwise distances ($k=2$), a natural question arises: \emph{what is the exact combinatorial property that made the recursive contraction in Section~\ref{sec:overview-recursion} succeed, and can it be extended to broader graph optimization problems?}

Looking back at the mechanics of our terminal distance algorithm, the recursion hinges on two structural features:
\begin{enumerate}[label=(\roman*),noitemsep,topsep=2pt]
  \item \textbf{Lossless edge decomposition:} If increasing the weight of $e=ab$ changes the distance, every optimal path at the lower-weight input must traverse $e$. In this case, cutting the shortest path across $e$ \textit{losslessly} decomposes the path into two shortest subpaths anchored at $a$ and $b$, that is, $d(s,t) = d(s,a) + w_e + d(b,t)$.
  \item \textbf{Dimensional drop in  sub-queries:} Crucially, each child subpath inherits only \emph{one} original terminal, while its other endpoint is an edge boundary from $V(B)$. This causes a dimensional collapse: pairing $H$ terminals with $2|B|$ bundle endpoints produces only $2|B| H$ child queries, shrinking the workload size from $O(H^2)$ to $O(|B| H)$ and driving geometric contraction.
\end{enumerate}
This suggests that our mechanism is not inherently tied to pairwise shortest paths. Rather, it applies to any graph optimization value that admits a lossless \emph{edge decomposition} into subproblems. More broadly, consider an arbitrary query $S = (s_1, \dots, s_r)$ specified by at most $k$ terminals ($r \le k$) for a constant $k \ge 2$, whose value $F_w(S) = \min_{P \in \mathcal P(S)} \sum_e \nu_e(P) w_e$ is the minimum cost among a public family of combinatorial structures $\mathcal P(S)$ with edge multiplicities bounded by $k$. 

We say that such an optimization problem is \emph{edge-decomposable} if for any candidate edge $e=ab$, there is a public set $\mathcal D_e(S)$ of child query pairs $(S'_1, S'_2)$ obtained by partitioning the terminals of $S$ into two nonempty parts $S_1, S_2$ and appending endpoints $a$ and $b$ (i.e., $S'_1 = S_1 \circ a$ and $S'_2 = b \circ S_2$, or vice versa). Defining the edge-routed surrogate
\[
  H_e(S;w) := \min_{(S'_1, S'_2)\in\mathcal D_e(S)} \bigl( F_w(S'_1) + w_e + F_w(S'_2) \bigr),
\]
we require that stitching the two child solutions across $e$ always forms a valid candidate solution ($H_e(S;w) \ge F_w(S)$), and that this decomposition is \emph{lossless} ($H_e(S;w) = F_w(S)$) whenever edge $e$ is indispensable to $S$ (meaning that every optimal solution for $S$ uses $e$, so $F_w^{\neg e}(S) > F_w(S)$). Under this general abstraction, the entire algorithmic pipeline from Section~\ref{sec:overview-terminals} and Section~\ref{sec:overview-recursion} carries over directly, with the parameters adjusted to the query arity $k$, which builds Theorem~\ref{lem:general-release}.

\section{Preliminaries}\label{sec:preliminaries}

Throughout this paper, all graphs are weighted and undirected, with public topology $G=(V,E)$,
$n=|V|$, $m=|E|$, and nonnegative private edge weights
$w\in\mathbb{R}_{\ge0}^{E}$. We write $d_w(u,v)$ for the shortest-path distance. We assume the graphs are connected without loss of generality: pairs in different public connected components have
distance $+\infty$ and can be reported deterministically.

\subsection{Basics of differential privacy}\label{sec:dp-basics}

\begin{definition}[Edge-weight differential privacy]\label{def:edge-privacy}
Two nonnegative weight vectors $w,w'$ on the same public graph are
\emph{neighboring}, written $w\sim w'$, if $w=w'$ or there is an edge
$e\in E$ such that $|w_e-w'_e|\le1$ and $w_f=w'_f$ for every other edge
$f\in E\setminus\{e\}$.
A randomized mechanism $\mathcal M$ is $(\eps,\del)$-differentially private
if, for every neighboring pair $w\sim w'$ and every measurable output event
$A$,
\[
 \Prb[\mathcal M(w)\in A]
 \le e^{\eps}\Prb[\mathcal M(w')\in A]+\del.
\]
We abbreviate $(\eps,0)$-DP as $\eps$-DP. All privacy guarantees in this
paper use this single-edge adjacency relation, as in~\cite{DinitzEtAl2025}; it is a restriction of the $\ell_1$ adjacency in~\cite{sealfon2016shortest} and gives a weaker privacy guarantee.
\end{definition}

\begin{definition}[Sensitivity]\label{def:sensitivity}
For a vector query $f:\mathbb R_{\ge0}^{E}\to\mathbb R^q$ and a norm
index $p\in\{1,2,\infty\}$, its $\ell_p$ sensitivity is
\[
 \Delta_p(f):=\sup_{w\sim w'}\|f(w)-f(w')\|_p.
\]
\end{definition}

\begin{lemma}[Postprocessing \cite{dwork2014algorithmic}]
\label{lem:postprocess}
Let $\mathcal M$ be $(\eps,\del)$-DP. If $g$ is a possibly randomized
mapping that uses only the output of $\mathcal M$, public information, and
fresh randomness, then $g\circ\mathcal M$ is also $(\eps,\del)$-DP.
\end{lemma}

\begin{lemma}[Adaptive sequential composition \cite{dwork2014algorithmic}]
\label{lem:composition}
Consider $r$ mechanisms applied sequentially to the same input. At step
$i$, the mechanism $\mathcal M_i$ may depend on the preceding output
transcript $y_{<i}$. Suppose that, for every fixed $y_{<i}$,
$\mathcal M_i(\cdot;y_{<i})$ is $(\eps_i,\del_i)$-DP, where the budgets
$\eps_i,\del_i$ are fixed in advance. Then the joint transcript is
$\left(\sum_{i=1}^r\eps_i,\sum_{i=1}^r\del_i\right)$-DP.
Early termination is allowed by padding the transcript with fixed outputs.
\end{lemma}

\begin{lemma}[Advanced composition
\cite{dwork2010boosting,dwork2014algorithmic}]
\label{lem:advanced-composition}
Suppose each of $r$ adaptively chosen mechanisms is $(\eps_0,\del_0)$-DP
for every fixed preceding transcript. For any $0<\del'<1$, their joint
release is $(\eps',r\del_0+\del')$-DP, where
\[
 \eps'=\eps_0\sqrt{2r\log(1/\del')}
          +r\eps_0(e^{\eps_0}-1).
\]
\end{lemma}

\begin{lemma}[Parallel composition on edge blocks]\label{lem:block-composition}
Let public edge blocks be pairwise disjoint. Run an $(\eta,\delta_0)$-DP
mechanism on each block, using only the weights in that block and independent
randomness. Their joint release is $(\eta,\delta_0)$-DP.
\end{lemma}
\begin{proof}
For any neighboring pair, the changed edge belongs to at most one block.
All other block outputs have the same joint distribution on the two inputs
and are independent of the affected block's randomness. Applying the DP
inequality to the affected block and averaging over the other outputs gives
the stated guarantee. If no block contains the changed edge, the entire
output distribution is unchanged.
\end{proof}

For a scale $b>0$, let $\Lap(b)$ denote the centered Laplace distribution
with density $x\mapsto(2b)^{-1}e^{-|x|/b}$.
Write $\Normal(0,\sigma^2 I_q)$ for a vector of $q$ independent centered
Gaussian variables, each with variance $\sigma^2$; $I_q$ is the identity
matrix of size $q$.

\begin{lemma}[Laplace mechanism \cite{dwork2006calibrating}]
\label{lem:laplace-priv}
Let $f:\mathbb R_{\ge0}^{E}\to\mathbb R^q$ have $\ell_1$ sensitivity
at most $\Delta_1>0$. For any $\eps>0$, the release
$f(w)+(Z_1,\ldots,Z_q)$ is $\eps$-DP when the $Z_i$ are independent
samples from $\Lap(\Delta_1/\eps)$.
\end{lemma}

\begin{lemma}[Gaussian mechanism \cite{dwork2014algorithmic}]
\label{lem:gaussian-mechanism}
Let $f:\mathbb R_{\ge0}^{E}\to\mathbb R^q$ have $\ell_2$ sensitivity
at most $\Delta_2>0$. For $0<\eps\le1$ and $0<\del<1/2$, the release
$f(w)+\Normal(0,\sigma^2 I_q)$ is $(\eps,\del)$-DP whenever
\[
 \sigma\ge\frac{\Delta_2\sqrt{2\log(2/\del)}}{\eps}.
\]
The same comparison holds for any fixed pair of means $\mu,\mu'\in\mathbb R^q$ with
$\|\mu-\mu'\|_2\le\Delta_2$: for every measurable set $A$,
\[
 \Prb[\mu+\Normal(0,\sigma^2 I_q)\in A]
 \le e^{\eps}\Prb[\mu'+\Normal(0,\sigma^2 I_q)\in A]+\del.
\]
\end{lemma}
The pairwise statement follows from the same Gaussian density comparison;
it will be used when a safety certificate controls a particular neighboring
pair. A query of sensitivity zero can instead be released exactly.

\begin{lemma}[Exponential mechanism
\cite{mcsherry2007mechanism,dwork2014algorithmic}]
\label{lem:exponential-mechanism}
Let $\mathcal Z$ be a finite, nonempty public candidate set. For each
$z\in\mathcal Z$, let $u(w,z)$ be a score of sensitivity at most
$\Delta_u>0$. For $\eps>0$, sample an output $\widehat z$ according to
\[
 \Prb[\widehat z=z]
 =\frac{\exp(\eps u(w,z)/(2\Delta_u))}
        {\sum_{z'\in\mathcal Z}\exp(\eps u(w,z')/(2\Delta_u))}.
\]
This mechanism is $\eps$-DP. Moreover, for every fixed $w$ and
$0<\gamma<1$, with probability at least $1-\gamma$,
\[
 u(w,\widehat z)\ge\max_{z\in\mathcal Z}u(w,z)
                  -\frac{2\Delta_u}{\eps}
                         \log\frac{|\mathcal Z|}{\gamma}.
\]
\end{lemma}

The mechanism lemmas also apply after fixing a preceding transcript:
candidate sets, queries, and other parameters may be selected from that
transcript, provided the stated sensitivity bounds hold for every fixed
choice. Lemma~\ref{lem:composition} then accounts for the adaptive releases.

\begin{lemma}[Distance sensitivity]\label{lem:distance-lip}
For vertices $u,v$ in the same connected component and neighboring inputs
$w\sim w'$, one has $|d_w(u,v)-d_{w'}(u,v)|\le1$.
\end{lemma}
\begin{proof}
Every simple path uses the changed edge at most once, so its weight changes
by at most one. Evaluating a shortest path for $w$ under $w'$ gives
$d_{w'}(u,v)\le d_w(u,v)+1$. Exchanging $w,w'$ gives the reverse bound.
\end{proof}

\subsection{Probability tools}\label{sec:probability-tools}

\begin{lemma}[Noise tails~\cite{vershynin2019high}]\label{lem:noise-tails}
Let $b,\sigma>0$, $0<\gamma<1$, and let $q\ge1$ be an integer.
\begin{enumerate}[label=\textup{(\roman*)},leftmargin=*]
\item If $Z\sim\Lap(b)$, then for every $t\ge0$,
\[
 \Prb[Z>bt]=\Prb[Z<-bt]=\tfrac12e^{-t},
 \qquad \Prb[|Z|>bt]=e^{-t}.
\]
For $q$ variables with this marginal distribution, with probability at
least $1-\gamma$,
\[
 \max_i|Z_i|\le b\log(q/\gamma).
\]
\item If $Z\sim\Normal(0,\sigma^2)$, then for every $t\ge0$,
$\Prb[|Z|>t]\le2e^{-t^2/(2\sigma^2)}$.
For $q$ variables with this marginal distribution, with probability at
least $1-\gamma$,
\[
 \max_i|Z_i|\le\sigma\sqrt{2\log(2q/\gamma)}.
\]
\end{enumerate}
Neither bound for a maximum requires independence.
\end{lemma}

\begin{lemma}[Random shortcut hits a fixed path family~\cite{ChenNarayananXu2022,GhaziEtAl2022APSD}]\label{lem:landmark-hitting}
Let $G$ have $n\ge2$ vertices, and fix a family $\mathcal P$ of
$N\ge1$ simple paths. Choose a uniformly
random set $S\subseteq V$ of $L$ distinct vertices, where $1\le L\le n$.
For $0<\gamma<1$, define the hop threshold
\[
 r_*:=\min\left\{n-1,
       \left\lceil\frac nL\log\frac{2N}{\gamma}\right\rceil\right\}.
\]
With probability at least $1-\gamma$, every path in $\mathcal P$ with
more than $r_*$ edges has a vertex in $S$ among its first $r_*$ vertices
and among its last $r_*$ vertices.
\end{lemma}
\begin{proof}
If $r_*=n-1$, no simple path has more than $r_*$ edges. Otherwise, for
any fixed set $A$ of $r_*$ vertices, sampling without replacement gives
\[
 \Prb[S\cap A=\varnothing]
 =\frac{\binom{n-r_*}{L}}{\binom nL}
 \le(1-r_*/n)^L
 \le e^{-Lr_*/n}
 \le\frac{\gamma}{2N}.
\]
When $L>n-r_*$, the numerator is zero and the bound still holds.
Apply this estimate to the first and last $r_*$ vertices of each eligible
path and take a union bound over at most $2N$ sets.
\end{proof}

For APSD on a fixed weight vector, we can arbitrarily fix one canonical shortest path for each vertex pair before terminal sampling, which yields $N \le n^2$ and $r_* = O((n/L)\log(n/\gamma))$. Crucially, Lemma~\ref{lem:landmark-hitting} is applied only to this pre-selected family of $n^2$ paths, avoiding a union bound over all exponentially many simple paths in $G$.

\section{The Recursive Graph-Value Release (Proof of Theorem~\ref{lem:general-release})}\label{app:general-proof}

In this section, we begin by formalizing the framework of edge-decomposable query families and detailing our algorithm which underlies Theorem~\ref{lem:general-release}, and give the corresponding analysis. 

\subsection{Edge-decomposable graph values}
We formalize edge-decomposable problems as follows:
\begin{definition}[Edge-decomposable graph query family]\label{def:edge-decomposable}
Let $G=(V,E)$ be a connected public graph with private non-negative edge weights $w \in \mathbb R_{\ge0}^E$ under single-edge adjacency. Fix maximum query arity $k \ge 2$.
A query is a tuple of terminals $S=(s_1,\ldots,s_r) \in V^r$ with $1 \le r \le k$.
A query family is \emph{edge-decomposable} if it satisfies:

\begin{enumerate}[label=\textbf{(A\arabic*)},leftmargin=*]
\item \textbf{Edge-weight objective.}
Each valid query $S$ has a finite, public set $\mathcal P(S)$ of candidate solutions. Each $P\in\mathcal P(S)$ defines an edge multiplicity vector $\nu(P)\in\{0,\ldots,k\}^E$, giving cost $c_w(P) := \sum_{e\in E}\nu_e(P)w_e$. The query value is
\begin{equation}\label{gen:eq:value}
  F_w(S) := \min_{P\in\mathcal P(S)} c_w(P).
\end{equation}
Restricting to solutions avoiding edge $e$ ($\nu_e(P)=0$) gives the restricted optimum
\begin{equation}\label{gen:eq:avoid}
  F_w^{\neg e}(S) := \min_{\substack{P\in\mathcal P(S) \\ \nu_e(P)=0}} c_w(P) \quad (\text{with } \min\varnothing=+\infty).
\end{equation}

\item \textbf{Public terminal decomposition.}
For each nonconstant query $S$ and edge $e=ab$, there is a nonempty public set $\mathcal D_e(S)$ of child query pairs $(S'_1,S'_2)$ formed by partitioning $S$ across $e$:
\begin{equation}\label{gen:eq:children}
  S'_1 = S_I \circ u, \qquad S'_2 = v \circ S_{[r]\setminus I}, \qquad \text{where } \varnothing \ne I \subsetneq [r] \text{ and } \{u,v\}=\{a,b\}.
\end{equation}
Each child query has arity at most $k$ and inherits strictly fewer original terminals ($|I| < r$ and $r - |I| < r$). All sets $\mathcal D_e(S)$ are independent of $w$.

\item \textbf{Domination and exactness.}
Define the edge-routed surrogate value
\begin{equation}\label{gen:eq:hub}
  H_e(S;w) := \min_{(S'_1,S'_2)\in\mathcal D_e(S)} \bigl(F_w(S'_1) + w_e + F_w(S'_2)\bigr).
\end{equation}
For every weight vector $w \ge 0$, nonconstant query $S$, and edge $e \in E$, it holds that
\begin{align}
  H_e(S;w) &\ge F_w(S), \label{gen:eq:upper}\\
  F_w^{\neg e}(S) > F_w(S) &\ \Longrightarrow\ H_e(S;w) = F_w(S). \label{gen:eq:exact}
\end{align}
\end{enumerate}
Here, constant queries are queries whose answer is independent of the edge weights and can be released with zero privacy budget (e.g., $d(u,u) = 0$ for $u\in[n]$ in a shortest-distance query).
\end{definition}

Conditions (A1)--(A3) are the structural hypotheses of
Theorem~\ref{lem:general-release}. The forbidden-edge optimum is used only to
state and verify exactness; the private mechanism evaluates $F$ and the public
decompositions, not $F^{\neg e}$.
Distances use length-two tuples. For median release with $k\ge3$, the
same family contains length-two distance queries and length-$k$ median
queries; the tuple length determines the objective.

For a vector $x=(x_1,\dots,x_q)$, write
$\os_k^\downarrow(x)$ for its $k$th largest coordinate and
$\os_k^\uparrow(x)$ for its $k$th smallest coordinate.  Order statistics are
$1$-Lipschitz in $\ell_\infty$.

Throughout this section, the maximum query arity $k \ge 2$ is a fixed public constant. 
To ease notation, all query objectives, surrogate bounds, and gaps are normalized by $k$:
\[
  f_S(w) := \frac{F_w(S)}{k}, \qquad 
  h_e(S;w) := \frac{H_e(S;w)}{k}, \qquad 
  g_e(S;w) := h_e(S;w) - f_S(w).
\]
For any non-empty edge bundle $B \subseteq E$, we define the joint upper surrogate and its gap:
\[
  h_B(S;w) := \min_{e\in B} h_e(S;w), \qquad 
  a_B(S;w) := h_B(S;w) - f_S(w) = \min_{e\in B} g_e(S;w).
\]

\subsection{Structural properties of edge-decomposable problems}
Here, we introduce some properties of the edge-decomposable problems defined in Definition~\ref{def:edge-decomposable} that are necessary for our following analysis. Recall that all sensitivities below use the single-edge adjacency of Definition~\ref{def:edge-privacy}.


\begin{lemma}[Sensitivity bounds and edge influence]\label{gen:lem:influence}
The functions $f_S,h_e(S),g_e(S),a_B(S)$ have sensitivities at most
$1,3,4,4$, respectively, and $g_e(S)\ge0$.
If neighboring inputs $w,w'$ differ at edge $e$, then
\begin{equation}
 f_S(w)\ne f_S(w')
 \quad\Longrightarrow\quad
 \max\{g_e(S;w),g_e(S;w')\}\le3.
 \label{gen:eq:influence}
\end{equation}
\end{lemma}
\begin{proof}
For neighboring inputs, every feasible solution's cost changes by at most
$k$, since only one edge changes and its multiplicity is at most $k$.
Taking minima and dividing by $k$ proves the first sensitivity bound.
Each normalized candidate in \eqref{gen:eq:hub} is the sum of two
functions of sensitivity one and $w_e/k$, so its sensitivity is at most
$2+1/k\le3$. Subtraction gives the gap bound, and taking the minimum
over $e\in B$ gives the bound for $a_B$.
Nonnegativity follows from \eqref{gen:eq:upper}.

For the influence claim, reverse the neighboring pair if necessary so that
the weight of $e$ increases from $w$ to $w'$.
Every feasible cost is nondecreasing, so a changed optimum must increase.
If $F_w^{\neg e}(S)=F_w(S)$, an old optimum avoiding $e$ would keep its
cost at $w'$, contradicting the increase. Thus
$F_w^{\neg e}(S)>F_w(S)$, and \eqref{gen:eq:exact} gives $g_e(S;w)=0$.
Using the sensitivity bound for $h_e$ and monotonicity of $f_S$,
\[
 g_e(S;w')
 \le h_e(S;w)+3-f_S(w)
 =3.
\]
Reversing the pair proves the claim for a decrease.
\end{proof}

\begin{lemma}[Child workload compression]\label{gen:lem:workload-compression}
Fix a maximum query arity $k \ge 2$ and set $A = 2k^2$. Let $\mathcal Q$ be a workload 
of valid queries defined over a public vertex set $W \subseteq V$ with $H = |W| \ge 1$. 
For any non-empty edge bundle $B \subseteq E$, let 
\[
  W' := W \cup V(B)
\]
be the augmented vertex set, and let $\mathcal Q'$ denote the collection of all distinct, 
non-constant child queries appearing in the decomposition families $\mathcal D_e(S)$ 
across all $e \in B$ and $S \in \mathcal Q$. Then, $(W', \mathcal Q')$ is determined 
solely by $(W, \mathcal Q, B)$ and satisfies
\begin{equation}\label{gen:eq:compression-bounds}
  |\mathcal Q| \le A H^k, \qquad
  |\mathcal Q'| \le A H^{k-1} |B|, \qquad
  H \le |W'| \le H + 2|B|.
\end{equation}
\end{lemma}

\begin{proof}
Every query $S \in \mathcal Q$ is a sequence of length $r \le k$ chosen from $W$, giving 
$|\mathcal Q| \le \sum_{r=1}^k H^r \le k H^k \le A H^k$. 
To bound the size of $\mathcal Q'$, let $X = V(B)$ be the set of endpoints of the selected edges, 
so $|X| \le 2|B|$. By the structural decomposition condition~\eqref{gen:eq:children}, each child 
query $S' \in \mathcal D_e(S)$ contains exactly one distinguished terminal from $X$ (an endpoint 
of edge $e$), while its remaining $r-1$ terminals are inherited from the original query $S \subseteq W$. 
Allowing the distinguished terminal from $X$ to appear at any of the $r \le k$ positions, the number 
of distinct non-constant child queries of length $r$ is at most $r |X| H^{r-1}$. Summing over all 
possible lengths $r \in [k]$ yields
\[
  |\mathcal Q'| \le |X| \sum_{r=1}^k r H^{r-1} \le k^2 |X| H^{k-1} \le 2k^2 |B| H^{k-1} = A H^{k-1} |B|.
\]
The bounds on $|W'|$ follow immediately from $|V(B)| \le 2|B|$.
\end{proof}

\begin{lemma}[Stable surrogate reconstruction]\label{gen:lem:surrogate-stability}
Let $B \subseteq E$ be a bundle of edges selected at the current layer, and let $\mathcal Q'$ 
be the child query workload defined in Lemma~\ref{gen:lem:workload-compression}. 
Suppose we are provided with:
\begin{enumerate}[label=\alph*),noitemsep,topsep=2pt]
  \item Private child estimates $y = (y_{S'})_{S' \in \mathcal Q'}$ (obtained from the recursive call) 
  satisfying $\max_{S' \in \mathcal Q'} |y_{S'} - f_{S'}(w)| \le E'$;
  \item Private edge weights $z = (z_e)_{e \in B}$ (obtained via independent Laplace perturbation) 
  satisfying $\|z - w_B\|_\infty \le \xi$.
\end{enumerate}
For each query $S \in \mathcal Q$, construct the private upper surrogate estimate $\overline h_S$ by
\begin{equation}\label{gen:eq:reconstruct-explicit}
  \overline h_S := \min_{\substack{e \in B \\ (S'_1, S'_2) \in \mathcal D_e(S)}}
  \left( y_{S'_1} + \frac{z_e}{k} + y_{S'_2} \right),
\end{equation}
where any constant child query with known value zero is assigned exactly $0$. 
Then, $\overline h$ simultaneously approximates the true edge-bundle upper bound $h_B(w)$ within
\begin{equation}\label{gen:eq:proxy-error-explicit}
  \|\overline h - h_B(w)\|_\infty \le 2E' + \frac{\xi}{k} \le 2E' + \xi.
\end{equation}
\end{lemma}

\begin{proof}
Recall that the exact normalized surrogate bound for bundle $B$ is given by
\[
  h_B(S; w) = \min_{\substack{e \in B \\ (S'_1, S'_2) \in \mathcal D_e(S)}} 
  \left( f_{S'_1}(w) + \frac{w_e}{k} + f_{S'_2}(w) \right).
\]
Fix any $e \in B$ and any valid child decomposition $(S'_1, S'_2) \in \mathcal D_e(S)$. 
By the triangle inequality and the accuracy guarantees on $y$ and $z$, the candidate evaluation 
under noisy estimates differs from the exact candidate cost by at most
\[
 \begin{aligned}
 &\left| \left(y_{S'_1} + \frac{z_e}{k} + y_{S'_2}\right)
       - \left(f_{S'_1}(w) + \frac{w_e}{k} + f_{S'_2}(w)\right) \right|\\
 &\qquad\le |y_{S'_1} - f_{S'_1}(w)| + \frac{|z_e - w_e|}{k}
               + |y_{S'_2} - f_{S'_2}(w)|\\
 &\qquad\le 2E' + \frac{\xi}{k}.
 \end{aligned}
\]
Every noisy candidate is therefore at least
$h_B(S;w)-(2E'+\xi/k)$. Conversely, evaluating a decomposition that attains
the exact minimum gives a noisy candidate of cost at most
$h_B(S;w)+(2E'+\xi/k)$. Taking the minimum of the noisy candidates yields
\[
 h_B(S;w)-(2E'+\xi/k)
 \le \overline h_S
 \le h_B(S;w)+(2E'+\xi/k).
\]
The bounds hold simultaneously for every $S\in\mathcal Q$, proving
\eqref{gen:eq:proxy-error-explicit}.
\end{proof}

\subsection{Algorithm}\label{app:sec:algo-modular}

The overall algorithm (Algorithm~\ref{alg:recursive-driver}) proceeds recursively across layers; at each non-base step, it invokes two main subroutines:
\begin{enumerate}[label=\textbf{Step \arabic*:},leftmargin=*]
  \item \textbf{Private Edge Covering (Algorithm~\ref{alg:cover-bundle}):} 
  Privately selects a small bundle $B \subseteq E$ of influential edges using the Exponential Mechanism with order-statistic scores, ensuring that every unselected edge can influence at most $C$ remaining queries.
  
  \item \textbf{Certified Residual Correction (Algorithm~\ref{alg:certified-correction}):} 
  Constructs an upper proxy from child recursive calls and releases a truncated residual correction via Propose-Test-Release (PTR), certifying that the added Gaussian noise scales with $\sqrt C$ rather than $\sqrt q$, where $q$ is the number of queries.
\end{enumerate}
These steps are managed by the recursive driver (Algorithm~\ref{alg:recursive-driver}), which contracts the query workload at each layer until reaching the base condition.

\subsubsection{Private covering of influential edges}
When an edge weight $w_e$ is perturbed, it only alters queries for which $e$ is critical, meaning $g_e(S; w) \approx 0$. 
The purpose of $\mathsf{CoverBundle}$ is to find a small set of edges $B$ such that the joint gap $a_B(S; w) = \min_{e\in B} g_e(S; w)$ drops below a public threshold $T$ for all but at most $C$ queries near each individual edge. In each round, candidate edge $e$ is evaluated by an order-statistic score:
\begin{equation}\label{gen:eq:selector-score-mod}
  s_e(B; w) := \frac{1}{4}\, \os_{C+1}^{\downarrow} \left( \left(\min\{a_B(S; w) - T,\; T - g_e(S; w)\}\right)_{S \in \mathcal Q} \right),
\end{equation}
which is positive if and only if adding $e$ drops at least $C+1$ queries from above $T$ to below $T$. The score is $1$-Lipschitz, permitting private sampling via the Exponential Mechanism. This follows the greedy exponential-mechanism template of private set cover~\cite{gupta2010differentially}; here coverage depends on the private weights, so we use a Lipschitz order-statistic score.

\begin{algorithm}[H]
\caption{$\mathsf{CoverBundle}(\mathcal Q, W, C, T, \eta, \delta_0, \beta_0)$: Private Edge Covering}
\label{alg:cover-bundle}
\PrintSemicolon
\KwIn{Workload $\mathcal Q$; vertex set $W$; influence budget $C$; threshold $T$; privacy and failure budgets $\eta, \delta_0, \beta_0$.}
\KwOut{An edge bundle $B \subseteq E$ of size $|B| \le 2 + \lfloor |\mathcal Q|/(C+1) \rfloor$.}

Set $q \leftarrow |\mathcal Q|$, $r_{\max} \leftarrow \lfloor \frac{q}{C+1} \rfloor + 1$, and $\eta_* \leftarrow \frac{\eta}{4\sqrt{r_{\max}\log(2/\delta_0)}}$\;
Initialize bundle $B \leftarrow \{e_0\}$ for a fixed default public edge $e_0 \in E$\;

\For{$r = 1, \dots, r_{\max}$}{
  Assign the stop action $\textsc{Stop}$ score $0$\;
  \ForEach{candidate edge $e \in E \setminus B$}{
    Compute $s_e(B; w)$ according to~\eqref{gen:eq:selector-score-mod}\;
  }
  Sample candidate $x^* \in (E \setminus B) \cup \{\textsc{Stop}\}$ with probability:
  \[
    \Prb[x^* = x] \propto \exp\left( \frac{\eta_*}{2} s_x(B; w) \right);
  \]
  \If{$x^* = \textsc{Stop}$}{
    \textbf{break}\;
  }
  $B \leftarrow B \cup \{x^*\}$\;
}
\Return $B$\;
\end{algorithm}

\subsubsection{Certified residual correction via PTR}
We use the propose-test-release paradigm of Dwork and Lei~\cite{dwork2009differential}.
Let $\overline h$ be an upper surrogate estimate obtained by combining child recursive estimates and noisy bundle weights. The residual to subtract is $\overline h_S-f_S(w)$. To zero out covered coordinates, we truncate the residual at threshold $\tau$; the PTR test protects privacy even when covering fails:
\begin{equation}\label{gen:eq:trunc-residual}
  c_S(w) := (\overline h_S - f_S(w) - \tau)_+.
\end{equation}
A coordinate $c_S(w)$ can be non-zero and sensitive to an edge $e$ only if $\overline h_S - f_S(w) > \tau$ (it is active) and $g_e(S; w) \le 3$ (it is influenced by $e$). 
To ensure that at most $C$ coordinates are simultaneously active and influenced, we construct a certified safety margin:
\begin{equation}\label{gen:eq:certificate-mod}
  \lambda_{e,S}(w) := \max\left\{\tau - (\overline h_S - f_S(w)),\; \frac{g_e(S;w)-3}{4}\right\}, \qquad
  \mathsf S(w) := \min_{e\in E} \os_{C+1}^{\uparrow} \left( (\lambda_{e,S}(w))_{S \in \mathcal Q} \right).
\end{equation}
Function $\mathsf S(w)$ has sensitivity at most $1$. If $\mathsf S(w) > 1$, the $\ell_2$-sensitivity of $c(w)$ is certified to be at most $\sqrt C$.

\begin{algorithm}[h]
\caption{$\mathsf{CertifiedCorrection}(\mathcal Q, \overline h, w, C, \tau, \eta, \delta_0)$: Certified PTR Correction}
\label{alg:certified-correction}
\PrintSemicolon
\KwIn{Workload $\mathcal Q$; proxy bound $\overline h$; private weights $w$; budget $C$; truncation $\tau$; parameters $\eta, \delta_0$.}
\KwOut{Corrected estimate vector $\widehat f \in \mathbb R^{|\mathcal Q|}$, or $\bot$ on safety failure.}

Compute safety certificate $\mathsf S(w)$ via~\eqref{gen:eq:certificate-mod}\;
Sample privacy test noise $Z \sim \Lap(1/\eta)$\;

\tcp{Propose-Test-Release: verify sensitivity bound throughout neighborhood}
\If{$\mathsf S(w) + Z \le 1 + \frac{1}{\eta}\log(2/\delta_0)$}{
  \Return $\bot$\; \tcp{Abort: safety certificate cannot be verified privately}
}

Compute truncated residuals $c_S(w) \leftarrow (\overline h_S - f_S(w) - \tau)_+$ for all $S \in \mathcal Q$\;
Sample calibrated Gaussian noise vector $G_{\rm res} \sim \mathcal N(0, \sigma_C^2 I_{|\mathcal Q|})$ with $\sigma_C \leftarrow \frac{\sqrt{2C\log(2/\delta_0)}}{\eta}$\;
\Return $\overline h - c(w) - G_{\rm res}$\;
\end{algorithm}

\subsubsection{Top-level recursive driver}

With the covering (Algorithm~\ref{alg:cover-bundle}) and correction steps (Algorithm~\ref{alg:certified-correction}) established, our main mechanism $\mathsf{RecursiveRelease}$ (Algorithm~\ref{alg:recursive-driver}) coordinates the multi-layer recursion. The public parameters, including the contraction factor $R = \max\{2, \lceil\exp(\sqrt{\log(h+2)})\rceil\}$, maximum depth $D = \lceil \frac{\log h}{\log R} \rceil$, and the per-step privacy and failure allocations in~\eqref{gen:eq:allocation} are determined once at the top level and passed as read-only parameters across all recursive calls. At any recursion level $j$, the algorithm directly perturbs the workload via Gaussian noise if $q \le 2C+2$ or $j=D$; otherwise, it privately covers high-influence edges, contracts the workload geometrically by factor $R$, recurses to level $j+1$, and post-processes the result via certified PTR correction.
Set $T:=4+\overline E_{\rm sel}+4r_T$ and, for $0\le j<D$,
\[
 \tau_j:=T+\overline E_{\rm sel}+2E_{j+1}+\xi+r_T,
\]
using the public bounds in~\eqref{gen:eq:global-selector}--\eqref{gen:eq:error-budgets}
and $\xi,r_T$ from~\eqref{gen:eq:test-margin}. A depth-$j$ call uses $T$ in
$\mathsf{CoverBundle}$ and $\tau_j$ in $\mathsf{CertifiedCorrection}$;
Lemma~\ref{gen:lem:stage} is applied with $E_{\rm sel}=\overline E_{\rm sel}$
and $E'=E_{j+1}$.

\begin{algorithm}[h]
\small
\caption{$\mathsf{RecursiveRelease}(W, \mathcal Q, j;\, G, w, \eps, \del, \beta)$: Main Algorithm}
\label{alg:recursive-driver}
\PrintSemicolon
\KwIn{Public graph $G=(V,E)$; private weights $w \in \mathbb R_{\ge0}^E$; active vertex set $W \subseteq V$; workload $\mathcal Q$; recursion depth $j \in \{0,\dots,D\}$; global budgets $\eps, \del, \beta$ (and fixed public parameters $R, D, \eta, \delta_0, \beta_0, T, (\tau_j)_{j<D}$).}
\KwOut{Private query estimates $(\widehat F(S))_{S \in \mathcal Q}$, or $\bot$ on safety failure.}

Deduplicate $\mathcal Q$; evaluate known-zero queries exactly as $0$ and remove them from $\mathcal Q$\;
\lIf{$\mathcal Q = \varnothing$}{\Return $\mathbf{0}_{|\mathcal Q|}$}

Set $H \leftarrow |W|$, $q \leftarrow |\mathcal Q|$, and influence threshold $C \leftarrow \lceil 192 A \cdot R H^{k-1} \rceil$\;

\tcp{--- Base Case: Workload is small enough for direct Gaussian perturbation ---}
\If{$q \le 2C + 2$ \textbf{or} $j = D$}{
  Sample $G \sim \mathcal N(0, \sigma_q^2 I_q)$ with $\sigma_q \leftarrow \frac{\sqrt{2q\log(2/\delta_0)}}{\eta}$\;
  \Return $k \cdot (f(w) + G)$\;
}

\tcp{--- Step 1: Privately cover high-influence edges ---}
$B \leftarrow \mathsf{CoverBundle}(\mathcal Q, W, C, T, \eta, \delta_0, \beta_0)$ via Algorithm~\ref{alg:cover-bundle}\;

\tcp{--- Step 2: Contract workload and recurse ---}
Construct augmented vertices $W' = W \cup V(B)$ and child workload $\mathcal Q'$ via Lemma~\ref{gen:lem:workload-compression}\;
$y \leftarrow \mathsf{RecursiveRelease}(W', \mathcal Q', j+1;\, G, w, \eps, \del, \beta)$\;
\lIf{$y = \bot$}{\Return $\bot$}
Normalize child estimates: $y \leftarrow y / k$\;

\tcp{--- Step 3: Reconstruct upper proxy from private bundle weights and child estimates ---}
Sample noisy edge weights $z_e \leftarrow w_e + \Lap(1/\eta)$ independently for all $e \in B$\;
Evaluate proxy upper bound vector $\overline h \in \mathbb R^{|\mathcal Q|}$ via Lemma~\ref{gen:lem:surrogate-stability} using $y$ and $z$\;

\tcp{--- Step 4: Certified PTR residual correction ---}
$\widehat f \leftarrow \mathsf{CertifiedCorrection}(\mathcal Q, \overline h, w, C, \tau_j, \eta, \delta_0)$ via Algorithm~\ref{alg:certified-correction}\;
\lIf{$\widehat f = \bot$}{\Return $\bot$}

\Return $k \cdot \widehat f$\;
\end{algorithm}

\medskip

The end-to-end mechanism is executed by invoking $\mathsf{RecursiveRelease}(U, \mathcal Q, 0;\, G, w, \eps, \del, \beta)$. In the following subsections, we establish the structural properties of this pipeline, analyze the privacy and utility of each step, and prove the final end-to-end bound.

\subsection{Private covering of edge influence}

Fix a current public workload of $q$ nonconstant queries and an integer
$1\le C<q$. Fix component budgets $0<\eta\le1/2$ and
$0<\delta_0,\beta_0<1/2$. We use the exponential mechanism from
Lemma~\ref{lem:exponential-mechanism} and advanced composition from
Lemma~\ref{lem:advanced-composition}.

Set
\begin{equation}\label{gen:eq:selector-parameters}
 r_{\max}=\left\lfloor\frac q{C+1}\right\rfloor+1,\qquad
 \eta_*=\frac{\eta}{4\sqrt{r_{\max}\log(2/\delta_0)}},\qquad
 E_{\rm sel}^{\,0}
 =\frac8{\eta_*}\log\frac{(m+1)r_{\max}}{\beta_0}.
\end{equation}
For a public threshold $T$, initialize $B=\{e_0\}$ for a fixed public
edge $e_0$. Give a candidate $e\notin B$ the score
\begin{equation}\label{gen:eq:selector-score}
 s_e(B;w)=\frac14\,
 \os_{C+1}^{\downarrow}
 \left(\left(\min\{a_B(S;w)-T,\ T-g_e(S;w)\}\right)_{S\in\mathcal Q}\right),
\end{equation}
and give a stop symbol score zero.
In each of at most $r_{\max}$ rounds, sample an item with probability
proportional to $\exp(\eta_*s/2)$.
Stop on the stop symbol; otherwise add the sampled edge to $B$.
Only unselected edges and the stop symbol are candidates.
Here $\os_j^\downarrow$ and $\os_j^\uparrow$ denote the $j$th largest
and smallest entries, respectively.

\begin{lemma}[Private robust covering]\label{gen:lem:bundle}
The selector is $(\eta,\delta_0)$-DP.
Every output, without any utility assumption, obeys
\begin{equation}\label{gen:eq:bundle-size}
 |B|\le2+\frac q{C+1}.
\end{equation}
For any public $E_{\rm sel}\ge E_{\rm sel}^{\,0}$, with probability
at least $1-\beta_0$ the following holds simultaneously for every $e$:
\begin{equation}\label{gen:eq:robust}
 \left|\left\{S:
 a_B(S;w)>T+E_{\rm sel},\quad
 g_e(S;w)<T-E_{\rm sel}\right\}\right|\le C.
\end{equation}
\end{lemma}
\begin{proof}
For any fixed preceding transcript $B$, both entries of the minimum
in \eqref{gen:eq:selector-score} have sensitivity at most four, by
Lemma~\ref{gen:lem:influence}. Minima and order statistics preserve the
largest coordinate perturbation, so the normalized score has sensitivity
at most one. Lemma~\ref{lem:exponential-mechanism} makes each round
$\eta_*$-DP. Applying Lemma~\ref{lem:advanced-composition} with
$r=r_{\max}$, per-round additive parameter zero, and
$\del'=\delta_0$ gives epsilon at most
\[
 \eta_*\sqrt{2r_{\max}\log(1/\delta_0)}
 +r_{\max}\eta_*(e^{\eta_*}-1)
 \le \frac{\eta\sqrt2}{4}
       +\frac{\eta^2}{8\log(2/\delta_0)}
 \le\eta,
\]
with additive privacy parameter $\delta_0$. Here $\eta_*\le1$ and
$e^u-1\le2u$ for $0\le u\le1$ were used.
Early termination can be padded by null rounds. The deterministic
bundle bound follows from the round cap and the initial edge.

Set $\Gamma=E_{\rm sel}^{\,0}/4$. The utility bound in
Lemma~\ref{lem:exponential-mechanism}, with at most $m+1$ candidates
and per-round failure probability $\beta_0/r_{\max}$, and a union bound
imply, except with probability $\beta_0$, that
each sampled score is at least the maximum current score minus $\Gamma$.
Work on this event. A selected edge with positive score has at least
$C+1$ query indices with $a_B(S)>T$ and $g_e(S)<T$. After adding it,
all those bundle gaps fall below $T$. They never rise again, so no query
can be charged twice. At most $\lfloor q/(C+1)\rfloor$ edge selections
can therefore have positive score.

If the algorithm stops, the zero-score stop selection implies that the
maximum score is at most $\Gamma$. If it reaches the round cap, some
selected edge must have had nonpositive score; at that round the maximum
score was at most $\Gamma$. Enlarging $B$ only decreases scores of
remaining edges, so the final maximum is at most $\Gamma$ in either case.
A violation of \eqref{gen:eq:robust} with $E_{\rm sel}=E_{\rm sel}^{\,0}$
would give an unselected edge score greater than $\Gamma$.
For an edge already in $B$, $a_B(S)\le g_e(S)$ makes such a violation
impossible. Increasing $E_{\rm sel}$ only shrinks the set in
\eqref{gen:eq:robust}.
\end{proof}

\subsection{Certified correction: sensitivity and privacy}

For one nonbase stage, choose a public
$E_{\rm sel}\ge E_{\rm sel}^{\,0}$ and a deterministic public child-error
budget $E'$. Its validity must be uniform over all possible child workloads.
Define
\begin{align}
 \xi&=\frac1\eta\log\frac{2m}{\beta_0},&
 r_T&=1+\frac1\eta\left(\log\frac2{\delta_0}+\log\frac2{\beta_0}\right),
                                                        \label{gen:eq:test-margin}\\
 T&=4+E_{\rm sel}+4r_T.                                 \label{gen:eq:threshold}
\end{align}
Run the selector with threshold $T$, construct the child list in
Lemma~\ref{gen:lem:workload-compression}, and make one recursive call for all its values.
If the child returns $\bot$, return $\bot$.
Otherwise privately release
\[
 z=w_B+W_B,\qquad (W_B)_e\ \text{independent } \Lap(1/\eta),
\]
and form $\overline h$ by \eqref{gen:eq:reconstruct-explicit}.
Set the public bounds
\begin{equation}\label{gen:eq:tau}
 \eta_H=2E'+\xi,\qquad
 \tau=T+E_{\rm sel}+\eta_H+r_T.
\end{equation}
For each query define a correction and an influence certificate:
\begin{align}
 c_S(w)&=(\overline h_S-f_S(w)-\tau)_+,                    \label{gen:eq:correction}\\
 \lambda_{e,S}(w)
   &=\max\left\{\tau-(\overline h_S-f_S(w)),\
                    \frac{g_e(S;w)-3}{4}\right\},         \label{gen:eq:lambda}\\
 \mathsf S(w)
   &=\min_{e\in E}\os_{C+1}^{\uparrow}
                         ((\lambda_{e,S}(w))_{S\in\mathcal Q}).
                                                               \label{gen:eq:safety}
\end{align}
All sensitivity statements about these functions fix the preceding
transcript, including $B$ and $\overline h$; no accuracy assumption on
that transcript is made unless stated.

\begin{lemma}[Certificate regularity and usefulness]\label{gen:lem:certificate}
For every fixed transcript, $\mathsf S$ has sensitivity at most one.
If \eqref{gen:eq:robust} holds and
$\norm{\overline h-h_B(w)}_\infty\le\eta_H$, then
$\mathsf S(w)\ge r_T$.
\end{lemma}
\begin{proof}
In \eqref{gen:eq:lambda}, the first entry has sensitivity at most one
because $f_S$ does; the second does as well because $g_e$ has sensitivity
at most four.
The maximum, the order statistic, and the minimum over edges preserve
this bound.

For usefulness, fix an edge $e$.
If $\lambda_{e,S}(w)<r_T$, the first entry gives
\[
 \overline h_S-f_S(w)>\tau-r_T=T+E_{\rm sel}+\eta_H,
\]
and hence $a_B(S;w)>T+E_{\rm sel}$.
The second entry gives
\[
 g_e(S;w)<3+4r_T<T-E_{\rm sel}.
\]
Property \eqref{gen:eq:robust} permits at most $C$ queries satisfying both.
The $(C+1)$st smallest certificate is therefore at least $r_T$ for
each edge, and so is their minimum.
\end{proof}

\begin{lemma}[Certified local sensitivity]\label{gen:lem:local}
Fix any preceding transcript, even an inaccurate one.
For neighboring inputs $w\sim w'$,
\begin{equation}\label{gen:eq:local}
 \mathsf S(w)>1\ \text{or}\ \mathsf S(w')>1
 \quad\Longrightarrow\quad
 \norm{c(w)-c(w')}_2\le\sqrt C.
\end{equation}
\end{lemma}
\begin{proof}
The claim is immediate when $w=w'$. Otherwise let $e$ be the changed edge
and reverse the pair if needed so that $\mathsf S(w)>1$.
If $c_S(w)\ne c_S(w')$, then $f_S(w)\ne f_S(w')$ and at least one
correction is positive. Since $f_S$ has sensitivity at most one,
\[
 \overline h_S-f_S(w)>\tau-1.
\]
The influence implication \eqref{gen:eq:influence} also gives
$g_e(S;w)\le3$. Both entries in \eqref{gen:eq:lambda} are therefore
less than $1$, so $\lambda_{e,S}(w)<1$.
Since $\mathsf S(w)>1$, at most $C$ queries satisfy this condition.
Each correction changes by at most one, because taking the positive part
does not increase an absolute difference. Thus at most $C$ coordinates
change, each by at most one, proving \eqref{gen:eq:local}.
\end{proof}

The correction release samples $Z\sim\Lap(1/\eta)$ and tests
\begin{equation}\label{gen:eq:ptr-test}
 \mathsf S(w)+Z>1+\frac1\eta\log\frac2{\delta_0}.
\end{equation}
On failure it returns $\bot$. On passing it independently samples
\[
 G\sim\Normal(0,\sigma_C^2 I_q),\qquad
 \sigma_C=\frac{\sqrt{2C\log(2/\delta_0)}}{\eta},
\]
and returns the normalized estimate
$\widehat f=\overline h-c(w)-G$.

\begin{lemma}[PTR privacy on the entire domain]\label{gen:lem:ptr}
For every fixed preceding transcript, the test and correction release
are $(2\eta,2\delta_0)$-DP.
No robust-cover or reconstruction-accuracy event is assumed.
\end{lemma}
\begin{proof}
Fix neighboring inputs $w\sim w'$. The sensitivity bound in
Lemma~\ref{gen:lem:certificate}, the Laplace mechanism
(Lemma~\ref{lem:laplace-priv}), and postprocessing
(Lemma~\ref{lem:postprocess}) make the threshold bit $\eta$-DP.
If either input has certificate greater than $1$,
Lemma~\ref{gen:lem:local} bounds the pairwise difference of Gaussian means
by $\sqrt C$. The pairwise Gaussian comparison in
Lemma~\ref{lem:gaussian-mechanism} therefore gives
$(\eta,\delta_0)$ privacy for a fresh noisy correction at this pair.
Sequential composition, as in Lemma~\ref{lem:composition}, with the threshold bit gives
$(2\eta,\delta_0)$. On a failed test, suppressing the correction is
postprocessing (Lemma~\ref{lem:postprocess}).

If both certificate values are at most $1$, the one-sided Laplace tail in
Lemma~\ref{lem:noise-tails} bounds the passing probability by
$\delta_0/4$ at either input. Each output law is
within total variation $\delta_0/4$ of the point mass at $\bot$.
Their total variation distance is therefore at most $\delta_0/2$,
which gives privacy for every event, including events containing
$\bot$. The stated conservative bound covers both cases.
\end{proof}

\begin{lemma}[One complete stage]\label{gen:lem:stage}
Excluding its child call, a nonbase stage has privacy cost at most
$(4\eta,3\delta_0)$.
If the child succeeds with normalized error at most $E'$ except with
probability $\beta'$, uniformly for every possible child workload, then
the parent succeeds except with probability $\beta'+4\beta_0$ and has error
\begin{equation}\label{gen:eq:stage-error}
 \norm{\widehat f-f(w)}_\infty
 \le 2E'+\xi+4+2E_{\rm sel}+5r_T+
       \frac2\eta\sqrt{C\log(2/\delta_0)\log(2q/\beta_0)}.
\end{equation}
\end{lemma}
\begin{proof}
The selector costs $(\eta,\delta_0)$ privacy.
For fixed $B$, neighboring inputs change at most one coordinate of $w_B$
by at most one. Thus Lemma~\ref{lem:laplace-priv} gives privacy cost
$(\eta,0)$ for its noisy release. Lemma~\ref{gen:lem:ptr} costs
$(2\eta,2\delta_0)$. Lemma~\ref{lem:composition} gives the stated
nonchild cost by adding these budgets.
The comparisons here are of continuation kernels at the same fixed
transcript; they do not assert that conditioning on a private transcript
preserves privacy of the original input distributions.

For utility, four new bad events suffice.
The robust-cover event fails with probability at most $\beta_0$.
The Laplace tail bound in Lemma~\ref{lem:noise-tails} and a union bound
over the selected coordinates give
\[
 \Prb[\norm{W_B}_\infty>\xi]\le |B|e^{-\eta\xi}\le\beta_0/2.
\]
When the child and these two events succeed,
Lemma~\ref{gen:lem:surrogate-stability} gives proxy error at most $\eta_H$ and
Lemma~\ref{gen:lem:certificate} gives $\mathsf S(w)\ge r_T$.
By \eqref{gen:eq:test-margin} and the one-sided Laplace tail in
Lemma~\ref{lem:noise-tails}, the test then fails with probability at most
$\beta_0$. The Gaussian maximum bound in the same lemma gives
\[
 \norm{G}_\infty
 \le\frac2\eta\sqrt{C\log(2/\delta_0)\log(2q/\beta_0)}
\]
except with probability $\beta_0$.

It remains to bound the deterministic clipping error.
For each coordinate,
\[
 \overline h_S-c_S(w)=\min\{\overline h_S,f_S(w)+\tau\}.
\]
Since $h_B(S;w)\ge f_S(w)$ and the proxy error is at most $\eta_H$,
the displayed value lies in $[f_S(w)-\eta_H,f_S(w)+\tau]$.
Also $\tau\ge\eta_H$. Its absolute error is thus at most $\tau$.
Expand \eqref{gen:eq:tau} using \eqref{gen:eq:threshold} and add the Gaussian
error to obtain \eqref{gen:eq:stage-error}. Union bound the four new failure
events and the uniform child failure probability.
\end{proof}

\subsection{Putting it all together: proof of Theorem~\ref{lem:general-release}}

Let $A=2k^2$ as in Lemma~\ref{gen:lem:workload-compression} and set $K=192A$.
Choose public parameters
\begin{equation}\label{gen:eq:depth}
 R\ge2,\qquad D\in\mathbb Z_{\ge0},\qquad R^{D+1}\ge h.
\end{equation}
Allocate the component budgets
\begin{equation}\label{gen:eq:allocation}
 \eta=\frac{\eps}{4(D+1)},\qquad
 \delta_0=\frac{\delta}{3(D+1)},\qquad
 \beta_0=\frac{\beta}{4(D+1)}.
\end{equation}
Use $\xi,r_T$ from \eqref{gen:eq:test-margin}, and define the public bounds
\begin{align}
 \overline q&=\lceil Ah^k\rceil,&
 \overline C&=\lceil KR(2h)^{k-1}\rceil,&
 \overline r&=2+\left\lceil\frac{Ah}{KR}\right\rceil,       \label{gen:eq:size-bounds}\\
 \overline E_{\rm sel}
 &=\frac{32}{\eta}\sqrt{\overline r\log(2/\delta_0)}
              \log\frac{(m+1)\overline r}{\beta_0},&&&     \label{gen:eq:global-selector}\\
 B_{\rm G}
 &=\frac2\eta\sqrt{(2\overline C+2)\log(2/\delta_0)
                                      \log(2\overline q/\beta_0)},&&&
                                                               \label{gen:eq:global-gaussian}\\
 A_0&=\xi+4+2\overline E_{\rm sel}+5r_T+B_{\rm G}.&&&       \label{gen:eq:stage-budget}
\end{align}
For depth $j=0,\ldots,D$, set
\begin{equation}\label{gen:eq:error-budgets}
 E_j=A_0(2^{D-j+1}-1).
\end{equation}
These are normalized error budgets; they are not measured from private
outputs. All parameters in \eqref{gen:eq:allocation}--\eqref{gen:eq:error-budgets}
are fixed before accessing the private weights. Recall that at each recursion level $j$, Algorithm~\ref{alg:recursive-driver} operates as follows:
\begin{itemize}[leftmargin=*]
  \item \textbf{Base case ($q \le 2C+2$ or $j=D$):} If the workload is sufficiently small or the maximum recursion depth is reached, the query values are directly perturbed via the Gaussian mechanism with noise calibrated to $\ell_2$-sensitivity $\sqrt q$.
  \item \textbf{Recursive reduction ($q > 2C+2$ and $j < D$):} Otherwise, the algorithm reduces the instance through four successive steps:
  \begin{enumerate}[label=(\alph*),noitemsep,topsep=2pt]
    \item \emph{Edge covering:} privately identify a small bundle $B \subseteq E$ of high-influence edges via $\mathsf{CoverBundle}$ (Algorithm~\ref{alg:cover-bundle});
    \item \emph{Workload contraction and recursion:} construct the contracted child workload $\mathcal Q'$ (Lemma~\ref{gen:lem:workload-compression}) and make a recursive call to level $j+1$;
    \item \emph{Proxy reconstruction:} assemble the upper surrogate $\overline h$ using the child estimates and noisy bundle edge weights (Lemma~\ref{gen:lem:surrogate-stability});
    \item \emph{Certified residual correction:} safely release the residual correction via $\mathsf{CertifiedCorrection}$ (Algorithm~\ref{alg:certified-correction}) using PTR.
  \end{enumerate}
\end{itemize}
The root invokes $\mathsf{RecursiveRelease}(U,\mathcal Q,0)$ and multiplies all
numerical answers by $k$; failure remains $\bot$.
The depth guard makes the algorithm explicitly bounded. The next lemma
shows that every reached depth-$D$ state already satisfies $q\le2C+2$,
so the guard introduces no extra error.

\begin{lemma}[Contraction, vertex growth, and termination]\label{gen:lem:shrink}
On every execution, including executions where utility events fail, a
nonbase state has
\begin{equation}\label{gen:eq:contraction}
 |B|\le\frac{3q}{KRH^{k-1}},\qquad
 q'\le\frac{3A}{KR}q\le\frac qR,\qquad
 H'-H\le\frac{6q}{KRH^{k-1}}.
\end{equation}
Every reached state satisfies
\[
 h\le H_j\le2h,\qquad q_j\le Ah^kR^{-j}.
\]
At depth $D$, the Gaussian base condition holds.
The bounds in \eqref{gen:eq:size-bounds} dominate every reached
$q,C,r_{\max}$.
\end{lemma}
\begin{proof}
At a nonbase state, $q>2C+2$, so \eqref{gen:eq:bundle-size} gives
$|B|\le3q/C\le3q/(KRH^{k-1})$.
Apply Lemma~\ref{gen:lem:workload-compression}; since $K\ge3A$, this proves
\eqref{gen:eq:contraction}. The workloads therefore contract geometrically,
and the vertex sets are nested. Add their growth increments:
\[
 H_j-h
 \le\frac6{KRh^{k-1}}\sum_{i\ge0}Ah^kR^{-i}
 =\frac{6A}{K(R-1)}h
 \le h.
\]
This bound uses only deterministic bundle sizes; it does not condition
on a successful selector.

If depth $D$ is reached, \eqref{gen:eq:depth} implies
\[
 q_D\le\frac{Ah^k}{R^D}
       \le ARh^{k-1}
       \le2KRH_D^{k-1}
       \le2C_D+2.
\]
Thus the base condition holds there.
The bounds on $q,C$ follow from $q_j\le Ah^k$ and $H_j\le2h$.
At a nonbase stage,
\[
 r_{\max}\le1+\frac qC
 \le1+\frac{Ah}{KR}\le\overline r.
\]
Substitution into \eqref{gen:eq:selector-parameters} proves that
$\overline E_{\rm sel}$ bounds the selector's required error parameter.
\end{proof}

\begin{lemma}[Privacy of the complete recursion]\label{gen:lem:global-privacy} Fix $0<\epsilon,\del<1$ and $0<\beta<1/2$. On any input $G=([n],E)$ with weight vector $w$ and $U\subseteq[n]$, invoking Algorithm~\ref{alg:recursive-driver} with $\mathsf{RecursiveRelease}(U, \mathcal Q, 0;\, G, w, \eps, \del, \beta)$ is $(\eps,\delta)$-differentially private.
\end{lemma}

\begin{proof}
Let $w, w' \in \mathbb R_{\ge 0}^E$ be neighboring weight vectors differing on at most one edge $e^* \in E$ with $|w_{e^*} - w'_{e^*}| \le 1$. The execution of $\mathsf{RecursiveRelease}$ starting from root $(U, \mathcal Q, 0)$ generates an adaptive sequence of private releases across a single recursive branch of depth at most $D$. We track the cumulative privacy loss via adaptive sequential composition (Lemma~\ref{lem:composition}).

First, at any non-base recursion layer $j \in \{0, \dots, D-1\}$, the algorithm performs three operations interacting with the private weights $w$, excluding the recursive child call at Step~2:
\begin{enumerate}[label=(\roman*),noitemsep,topsep=2pt]
  \item In Step~1, by Lemma~\ref{gen:lem:bundle}, running $\mathsf{CoverBundle}$ via the Exponential Mechanism with order-statistic scores of sensitivity $1$ costs $(\eta, \delta_0)$-DP. The selected bundle $B$ and child specification $(W', \mathcal Q')$ become part of the public transcript.
  \item In Step~3, for any fixed bundle $B \subseteq E$, the weight vector $w_B$ has $\ell_1$-sensitivity at most $\|w - w'\|_1 \le 1$. Perturbing each coordinate with independent $\Lap(1/\eta)$ noise satisfies $(\eta, 0)$-DP by Lemma~\ref{lem:laplace-priv}.
  \item In Step~4, the proxy upper bound $\overline h$ is constructed purely from previous private transcripts (the recursive return $y$ and noisy weights $z_B$). Conditioned on any fixed proxy $\overline h$, Lemma~\ref{gen:lem:ptr} ensures that the PTR test and subsequent Gaussian residual release satisfy $(2\eta, 2\delta_0)$-DP unconditionally across the entire weight domain $\mathbb R_{\ge 0}^E$.
\end{enumerate}
Summing these three contributions via sequential composition (Lemma~\ref{lem:composition}), each non-base layer incurs a local privacy cost of at most $(\eta + \eta + 2\eta,\; \delta_0 + 0 + 2\delta_0) = (4\eta, 3\delta_0)$, as formalized in Lemma~\ref{gen:lem:stage}.

Next, the recursion terminates at a base case either when the workload satisfies $q \le 2C+2$ or when reaching the maximum depth $j = D$. The normalized query vector $f(w) = F_w/k$ has $\ell_2$-sensitivity at most $\sqrt q / k \le \sqrt q$. Calibrating Gaussian noise with scale $\sigma_q = \frac{\sqrt{2q\log(2/\delta_0)}}{\eta}$ makes the base release $(\eta, \delta_0)$-DP by Lemma~\ref{lem:gaussian-mechanism}.

Because each recursive call makes at most one child call, any complete execution encounters at most $D$ non-base layers and exactly one base layer. Applying adaptive sequential composition across all layers, the total privacy cost is bounded by:
\[
  \bigl(4D\eta + \eta,\; 3D\delta_0 + \delta_0\bigr) = \bigl((4D+1)\eta,\; (3D+1)\delta_0\bigr).
\]
Substituting the global parameter allocations from~\eqref{gen:eq:allocation}:
\[
  \eta = \frac{\eps}{4(D+1)}, \qquad \delta_0 = \frac{\delta}{3(D+1)},
\]
the total consumed privacy budget satisfies:
\[
  (4D+1)\eta = \frac{4D+1}{4D+4}\eps < \eps, \qquad (3D+1)\delta_0 = \frac{3D+1}{3D+3}\delta < \delta.
\]
Finally, multiplying output estimates by $k$, assigning known-zero constant queries exact value $0$, and aborting on safety failure preserve are post-processing, which concludes that the mechanism is $(\eps,\delta)$-DP by Lemma~\ref{lem:postprocess}.
\end{proof}

\begin{lemma}[Utility of the complete recursion]\label{gen:lem:global-utility}
With probability at least $1-\beta$, the root succeeds and
\begin{equation}\label{gen:eq:explicit-root}
 \boxed{\quad
 \max_{S\in\mathcal Q}|\widehat F(S)-F_w(S)|
 \le k A_0(2^{D+1}-1).
 \quad}
\end{equation}
All quantities on the right are the explicit public parameters
\eqref{gen:eq:allocation}--\eqref{gen:eq:stage-budget}.
\end{lemma}
\begin{proof}
By Lemma~\ref{gen:lem:shrink}, every base workload satisfies
$q\le2C+2\le2\overline C+2$ and $q\le\overline q$.
The Gaussian maximum bound in Lemma~\ref{lem:noise-tails} gives normalized error at most
$B_{\rm G}\le A_0$, except with probability $\beta_0$.
The same $B_{\rm G}$ bounds the correction-noise term in
\eqref{gen:eq:stage-error} at every nonbase state.

Induct backwards over depth. A base at depth $j$ has error at most
$A_0\le E_j$. If a child has error at most $E_{j+1}$, then
Lemma~\ref{gen:lem:stage} and the public parameter bounds give parent error
\[
 2E_{j+1}+A_0
 =A_0(2^{D-j+1}-1)
 =E_j.
\]
At each nonbase layer the four additional bad events have total
probability at most $4\beta_0$, conditionally on any earlier selection
of the workload. The base has one bad event of probability at most
$\beta_0$. Uniformity over child workloads and a union bound give
total failure at most $(4D+1)\beta_0\le\beta$.
Finally multiply the normalized root error $E_0$ by $k$.
\end{proof}

\begin{proof}[Proof of Theorem~\ref{lem:general-release}]
Privacy follows from Lemma~\ref{gen:lem:global-privacy}, and
Lemma~\ref{gen:lem:global-utility} supplies an explicit utility bound.
We now calculate its dependence on $h$ and the recursion depth. Let
\[
 L=\log\!\left(
 \frac{16(m+1)(\overline q+1)(D+1)}{\delta\beta}
 \right).
\]
Every logarithm in $A_0$ is $O(L)$.
Also
\[
 \overline C=O_{k}(Rh^{k-1}),\qquad
 \overline r=O_{k}(1+h/R).
\]
For $k\ge2$, $h\ge2$, and $R\ge2$,
$\sqrt{1+h/R}=O(\sqrt{Rh^{k-1}})$.
Consequently \eqref{gen:eq:stage-budget} implies
\[
 A_0\le
 c_{k}\frac{D+1}{\eps}
          \sqrt{Rh^{k-1}}\,L^{3/2}.
\]
Combining this with \eqref{gen:eq:explicit-root} yields
\begin{equation}\label{gen:eq:depth-error}
 \max_S|\widehat F(S)-F_w(S)|
 \le c'_{k}
 \frac{(D+1)(2^{D+1}-1)\sqrt R}{\eps}
 h^{(k-1)/2}L^{3/2}.
\end{equation}
In particular, the amplification factor $2^{D+1}-1$ has not been dropped.

For \eqref{eq:general-error}, choose
\[
 R=\max\{2,\exp(\sqrt{\log(h+2)})\},\qquad
 D=\left\lceil\frac{\log h}{\log R}\right\rceil.
\]
These satisfy \eqref{gen:eq:depth}, and
\[
 D=O(\sqrt{\log(h+2)}),\qquad
 2^D\sqrt R=\exp(O(\sqrt{\log(h+2)})).
\]
The remaining factors in \eqref{gen:eq:depth-error} are logarithmic in the
stated parameters. This proves \eqref{eq:general-error}.

Finally, Lemma~\ref{gen:lem:shrink} bounds every reached workload by the root
polynomial bound. A selector uses at most $q+1$ rounds, each involving
a polynomial number of value evaluations and order statistics.
Each stage makes only one recursive call. Thus efficient value and
decomposition evaluation imply a polynomial-time mechanism for fixed
$k$, with $D$ as chosen above.
\end{proof}

\section{Private Shortest-Path Distance Estimation}\label{sec:distance-estimation}

In this section, we instantiate our recursive framework to improve private shortest-path distance estimation. We first show that the shortest-path metric naturally satisfies the edge-decomposition conditions with arity $k=2$, yielding our terminal distance mechanism (Lemma~\ref{lem:terminal-list} and Corollary~\ref{thm:intro-terminal}). We then combine this terminal engine with random landmark shortcutting to prove our general-graph APSD guarantee (Theorem~\ref{thm:intro-general}). Finally, we couple the terminal mechanism with recursive balanced separators to establish our tight APSD bound for planar graphs (Theorem~\ref{thm:intro-planar-upper}).

\subsection{Terminal distance release (Proof of Corollary~\ref{thm:intro-terminal})}\label{sec:terminal}

For shortest-path distance estimation, queries consist of terminal pairs, i.e., tuples of length two: $S=(s,t)$ with ground-truth value $F_w(S)=d_w(s,t)$. 
The candidate solution set $\mathcal P(S)$ is the collection of all simple $s$--$t$ paths in $G$, where each path charges edges with multiplicity $\nu_e(P) \in \{0,1\}$, satisfying condition (A1) with $k=2$. Trivial queries with $s=t$ have distance zero.

For any candidate edge $e=ab$, we define the decomposition collection $\mathcal D_e(S)$ to consist of the two subproblem pairs:
\[
  \bigl((s,a),(b,t)\bigr) \quad \text{and} \quad \bigl((s,b),(a,t)\bigr),
\]
which yields the edge surrogate value:
\[
  H_e(S;w) = \min\bigl\{ d_w(s,a) + w_e + d_w(b,t),\; d_w(s,b) + w_e + d_w(a,t) \bigr\}.
\]
Each candidate in $H_e(S;w)$ corresponds to a valid $s$--$t$ walk traversing $e$, and therefore $H_e(S;w) \ge d_w(s,t)$, verifying \eqref{eq:intro-decomposition}. Furthermore, if forbidding edge $e$ strictly increases the distance (i.e., $F_w^{\neg e}(S) > F_w(S)$), then every shortest $s$--$t$ path must traverse $e$. Splitting such an optimal path across edge $e$ immediately proves that one of the two decompositions attains cost exactly $d_w(s,t)$, establishing $H_e(S;w) = F_w(S)$. Each child query contains one original terminal and one endpoint of $e$, so the terminal conditions are satisfied. This verifies Definition~\ref{def:edge-decomposable} with maximum arity $k=2$.
\begin{lemma}[Terminal-list release]\label{lem:terminal-list}
Let $\Q$ be any public list of vertex pairs in a connected public-topology graph $G=(V,E)$, and let $h\ge2$ be the number of distinct endpoints appearing in $\Q$.
For any $0 < \eps \le 1$ and $0 < \del, \beta < 1/2$, there is a polynomial-time $(\eps,\del)$-DP mechanism that outputs distance estimates $(\widehat d(u,v))_{(u,v)\in\Q}$ satisfying, with probability at least $1-\beta$,
\begin{equation}\label{eq:terminal-list-error}
  \max_{(u,v)\in\Q} \bigl|\widehat d(u,v) - d_w(u,v)\bigr|
  \le
  \mathcal E_2(h;\eps,\del,\beta)
  :=
  \frac{\sqrt h}{\eps}
  \exp\!\bigl(O(\sqrt{\log(h+2)})\bigr)
  \polylog\!\left(m,h,\frac1\del,\frac1\beta\right).
\end{equation}
Distances are measured in the full graph $G$.
\end{lemma}

\begin{proof}
Let $U \subseteq V$ be the set of distinct endpoints in $\Q$ with $|U|=h$. We apply Theorem~\ref{lem:general-release} with arity $k=2$ to the complete query workload $U \times U$. 
Trivial diagonal queries $(u,u)$ evaluate to zero and are released deterministically. 
Querying distances in $\Q$ corresponds to selecting a subset of the released outputs, which preserves $(\eps,\del)$-DP by postprocessing (Lemma~\ref{lem:postprocess}).
\end{proof}

\begin{proof}[Proof of Corollary~\ref{thm:intro-terminal}]
Let $T \subseteq V$ be the public set of $h$ terminals. We instantiate Lemma~\ref{lem:terminal-list} with the all-pairs workload $\Q = \binom{T}{2}$, immediately yielding simultaneous error $\mathcal E_2(h;\eps,\del,\beta)$.
\end{proof}

\begin{proposition}[Fixed-depth terminal release]\label{thm:fixed-depth}
For every fixed integer depth $J\ge0$, terminal-list release admits an $(\eps,\del)$-DP polynomial-time instantiation with simultaneous additive error
\[
  \widetilde O_J\!\left( \frac{h^{1/2+1/(2J+2)}}{\eps} \right).
\]
\end{proposition}

\begin{proof}
In our recursive framework (detailed in Section~\ref{app:general-proof}), the recursion depth $D$ and the contraction parameter $R$ can be chosen flexibly. Instead of the variable depth $D = \Theta(\sqrt{\log h})$, fixing depth $D = J$ and setting the contraction factor to $R = \max\{2, h^{1/(J+1)}\}$ ensures that the workload size contracts geometrically to the base case within $J$ layers. The factor-$2$ error amplification across layers becomes $2^J = O_J(1)$, while the per-layer noise scale is governed by $\sqrt R = O_J(h^{1/(2J+2)})$, yielding the claimed bound for $k=2$.
\end{proof}
\begin{remark}[Handling disconnected hosts and constant queries]
If $h \le 1$, all pairwise distances are trivially zero and answered with zero privacy budget. For disconnected graphs, we apply Lemma~\ref{lem:terminal-list} independently to the queries within each public connected component and report $+\infty$ between different components. Parallel composition (Lemma~\ref{lem:block-composition}) ensures that releasing estimates across edge-disjoint components preserves $(\eps,\del)$-DP without inflating the privacy budget.
\end{remark}

\subsection{General-graph APSD via shortcutting (Proof of Theorem~\ref{thm:intro-general})}\label{sec:general}

Following the shortcut reduction of Ghazi et al.~\cite[Lemma~19]{GhaziEtAl2022APSD} and Chen, Narayanan, and Xu~\cite{ChenNarayananXu2022}, merged in~\cite{ChenEtAl2023APSD}, we prove a generic compiler that takes any simultaneous private terminal distance oracle and converts it into a full all-pairs shortest-path distance (APSD) mechanism on general graphs. 

\paragraph{Mechanism description.}
Given $G=(V,E)$, private weights $w \in \R_{\ge 0}^E$, and a parameter $L \in [n]$:
\begin{enumerate}[leftmargin=*]
  \item Sample a uniformly random landmark set $S \subseteq V$ of size $L$.
  \item Run the terminal distance mechanism (Lemma~\ref{lem:terminal-list}) on all pairs in $S$ with privacy parameters $(\eps/2, \del)$ and failure probability $\beta/4$, obtaining estimates $\widehat d_S(s,t)$.
  \item Independently release each edge weight with Laplace noise: $\widetilde w_e := w_e + \Lap(2/\eps)$ for all $e \in E$. By Lemma~\ref{lem:noise-tails}, with probability at least $1-\beta/8$, every noisy edge weight satisfies $|\widetilde w_e - w_e| \le B_{\rm edge} := \frac{2}{\eps}\log\frac{8m}{\beta}$.
  \item Set the hop threshold $R := \min\{n-1, \lceil \frac{10n\log(8n/\beta)}{L} \rceil\}$. For each vertex pair $x,y$, compute the bounded-hop distance $\widehat d_R(x,y)$ as the minimum noisy weight over walks of at most $R$ edges (computed via Bellman--Ford dynamic programming; value is $+\infty$ if no such walk exists).
  \item For each $u \in V$, let $S_u := \{s \in S : h_G(u,s) \le R\}$ denote landmarks within unweighted hop distance $R$ from $u$. For all $u,v \in V$, output the combined distance estimate:
  \begin{equation}\label{eq:landmark-estimator-full}
    \widehat d(u,v) := \min\left\{ \widehat d_R(u,v),\; \min_{s\in S_u, t\in S_v} \bigl( \widehat d_R(u,s) + \widehat d_S(s,t) + \widehat d_R(t,v) \bigr) \right\}.
  \end{equation}
\end{enumerate}

\begin{lemma}[Bounded-hop perturbation under arbitrary minimizers]\label{lem:hop-perturbation}
Let $\widetilde w$ be any edge-weight vector satisfying $\max_{e\in E}|\widetilde w_e - w_e| \le B$. For $r \ge 0$, let $d_w^{(r)}(x,y)$ and $d_{\widetilde w}^{(r)}(x,y)$ denote the minimum weight of an $x$--$y$ walk using at most $r$ edges (with value $+\infty$ if none exists). Then, simultaneously for all pairs admitting such a walk:
\[
  \bigl| d_{\widetilde w}^{(r)}(x,y) - d_w^{(r)}(x,y) \bigr| \le rB.
\]
This bound holds deterministically and uniformly, even when $\widetilde w$ has negative coordinates and the minimizing walk depends on the noise.
\end{lemma}
\begin{proof}
Every walk $P$ with at most $r$ edges satisfies $|\widetilde w(P) - w(P)| \le \sum_{e \in P} |\widetilde w_e - w_e| \le rB$, accounting for edge traversals with multiplicity. Evaluating a $w$-optimal walk under $\widetilde w$ yields $d_{\widetilde w}^{(r)}(x,y) \le d_w^{(r)}(x,y) + rB$; swapping the roles of $w$ and $\widetilde w$ establishes the matching lower bound.
\end{proof}

\begin{lemma}[Shortcut reconstruction]\label{lem:landmark-reconstruct}
Suppose that the terminal release has error at most $E_{\rm term}$, every edge perturbation is bounded by $B_{\rm edge}$, and for one canonical shortest path $P_{uv}$ per pair, fixed independently of $S$, every $P_{uv}$ with $>R$ edges hits $S$ within its first and last $R$ vertices (Lemma~\ref{lem:landmark-hitting}). Then:
\[
  \max_{u,v \in V} \bigl| \widehat d(u,v) - d_w(u,v) \bigr| \le E_{\rm term} + 2RB_{\rm edge}.
\]
\end{lemma}
\begin{proof}
By Lemma~\ref{lem:hop-perturbation}, bounded-hop estimates satisfy $|\widehat d_R(x,y) - d_R(x,y)| \le RB_{\rm edge}$ simultaneously for all $x,y$.

Fix any pair $u,v \in V$. If a shortest $u$--$v$ path uses at most $R$ edges, then $d_R(u,v) = d_w(u,v)$, so $|\widehat d_R(u,v) - d_w(u,v)| \le RB_{\rm edge}$. Any composite candidate routes through true walks in $G$, so it cannot underestimate $d_w(u,v)$ by more than $E_{\rm term} + 2RB_{\rm edge}$.

If every shortest $u$--$v$ path contains more than $R$ edges, let $P=P_{uv}$ be the fixed canonical shortest path. By the hitting event, its first and last landmarks $s,t\in S$ lie among its first and last $R$ vertices, respectively. Subpath optimality ensures that $d_w(u,v) = d_w(u,s) + d_w(s,t) + d_w(t,v)$. Because the subpaths $u \leadsto s$ and $t \leadsto v$ use at most $R$ edges, evaluating this specific composite candidate yields:
\[
  \widehat d_R(u,s) + \widehat d_S(s,t) + \widehat d_R(t,v) \le d_w(u,v) + E_{\rm term} + 2RB_{\rm edge}.
\]
Taking the minimum over both families in \eqref{eq:landmark-estimator-full} completes the proof.
\end{proof}

\begin{lemma}\label{thm:landmark-compiler}
Suppose pairwise distances among $L$ terminals can be released with error $E_{\rm list}(L; \eps/2, \del, \beta/4)$ under $(\eps/2,\del)$-DP. Then there is an $(\eps,\del)$-DP mechanism for all-pairs shortest paths on general graphs with simultaneous additive error:
\[
  E_{\rm list}(L; \eps/2, \del, \beta/4) + \widetilde O\left( \frac{n}{L\eps} \right).
\]
\end{lemma}
\begin{proof}
Sampling $L$ terminals to form a shortcut set is public and data-independent. For any fixed shortcut sample $S\subseteq [n]$, the all-pair terminal distance release is $(\eps/2,\del)$-DP. The edge weights have $\ell_1$-sensitivity $1$, so noisy edge release is $(\eps/2,0)$-DP (Lemma~\ref{lem:laplace-priv}). By basic composition (Lemma~\ref{lem:composition}), the combined release is $(\eps,\del)$-DP, which is preserved under postprocessing (Lemma~\ref{lem:postprocess}).
Utility follows from Lemma~\ref{lem:landmark-reconstruct}, the noise tail bound (Lemma~\ref{lem:noise-tails}), the landmark hitting guarantee (Lemma~\ref{lem:landmark-hitting}, applied to the fixed canonical family with $N\le n^2$ and $\gamma=\beta/8$), and a union bound over failure events.
\end{proof}

\begin{proof}[Proof of Theorem~\ref{thm:intro-general}]
We instantiate Lemma~\ref{thm:landmark-compiler} with $L = \lceil n^{2/3} \rceil$ terminals, releasing the all-pair termnial distances via Corollary~\ref{thm:intro-terminal}. The terminal error contribution is:
\[
  E_{\rm list}(L) = \frac{L^{1/2}}{\eps} \exp\!\bigl(O(\sqrt{\log L})\bigr) \polylog(\cdots) = \frac{n^{1/3}}{\eps} \exp\!\bigl(O(\sqrt{\log n})\bigr) \polylog\!\left(m,n,\frac1\del,\frac1\beta\right),
\]
while the bounded-hop endpoint error scales as $\widetilde O(n/(L\eps)) = \widetilde O(n^{1/3}/\eps)$. Summing the two bounds establishes Theorem~\ref{thm:intro-general}.
\end{proof}

\begin{corollary}[Finite-depth general-graph exponents]\label{cor:fixed-general}
For any fixed integer $J\ge1$, setting $\gamma_J := \frac12 + \frac{1}{2J+2}$ and using the $J$-level terminal mechanism (Proposition~\ref{thm:fixed-depth}) with $L = \lceil n^{1/(1+\gamma_J)} \rceil$ yields an $(\eps,\del)$-DP APSD mechanism with error:
\[
  \widetilde O_J\!\left( \frac{n^{\gamma_J/(1+\gamma_J)}}{\eps} \right) = \widetilde O_J\!\left( \frac{n^{(J+2)/(3J+4)}}{\eps} \right).
\]
In particular, depths $J=1, 2, 3$ yield exponents $3/7, 2/5, 5/13$, respectively.
\end{corollary}

\subsection{Planar APSD via recursive separators (Proof of Theorem~\ref{thm:intro-planar-upper})}\label{sec:separator}

Next, we establish our tight $n^{1/4+o(1)}/\eps$ bound for planar graphs by coupling our terminal release mechanism with the recursive separator construction of Dinitz et al.~\cite{DinitzEtAl2025}.

\subsubsection{Edge-partitioned public decomposition}
Let $G_b=(V_b,E_b)$ be the public piece at node $b$ of a rooted decomposition tree. At an internal node, a public separator $S_b \subseteq V_b$ splits $G_b - S_b$ into connected components $C_1, \dots, C_k$. For each component $C_a$, define the child piece:
\begin{equation}\label{eq:child-piece}
  G_{ba} := \bigl( C_a \cup S_b,\; E_b[C_a \cup S_b] \setminus E_b[S_b] \bigr).
\end{equation}
Under this rule, internal separator edges $E_b[S_b]$ are owned exclusively by parent node $b$, while edges connecting $S_b$ to child components belong strictly to the corresponding child. The decomposition terminates at leaves of size $\le c_0$ and has depth at most $K$.

For any node $b$, let $A_b := V_b \cap \bigcup_{a \prec b} S_a$ denote the ancestor boundary vertices inherited by $b$. For a child $c$ of $b$, $A_c = (A_b \cup S_b) \cap V_c$. At each internal node $b$, we release the local distances in:
\begin{equation}\label{eq:separator-query-list}
  \Q_b^{\rm sep} := \binom{S_b}{2} \cup \set{\{x,y\} : x \in S_b,\; y \in A_b,\; x \ne y},
\end{equation}
measured within $G_b$. If every separator has size $|S_b| \le p$, then $|S_b \cup A_b| \le p(K+1)$.

\begin{lemma}[Level edge-disjointness]\label{lem:level-disjoint}
At every fixed depth of the decomposition tree, the edge sets of all node pieces are pairwise disjoint. Moreover, every original edge appears in at most one root-to-leaf path.
\end{lemma}
\begin{proof}
For a single node $b$, distinct components have no cross-edges, each edge joining $S_b$ to a component belongs to exactly one child, and internal edges $E_b[S_b]$ enter no child. Sibling edge sets are therefore disjoint. Inducting on depth proves the lemma.
\end{proof}

\subsubsection{Local recurrences and reconstruction invariants}
Let $\mathcal C(b)$ denote the children of node $b$, and let $d_b(x,y)$ denote the shortest-path distance in $G_b$ (with value $+\infty$ if $x,y$ lie in different components).

\begin{lemma}[Exact distance recurrences]\label{lem:boundary-recurrence}\label{lem:arbitrary-recurrence}
For every internal node $b$, the exact local distances satisfy:
\begin{align}
  d_b(s,y) &= \min\left\{ \min_{c\in\mathcal C(b)} d_c(s,y),\; \min_{c\in\mathcal C(b), x\in S_b} \bigl(d_c(s,x) + d_b(x,y)\bigr) \right\} && (s\in V_b,\ y\in A_b\cup S_b), \label{eq:boundary-exact} \\
  d_b(s,t) &= \min\left\{ \min_{c\in\mathcal C(b)} d_c(s,t),\; \min_{c,c'\in\mathcal C(b), x,y\in S_b} \bigl(d_c(s,x) + d_b(x,y) + d_{c'}(y,t)\bigr) \right\} && (s,t\in V_b). \label{eq:arbitrary-exact}
\end{align}
\end{lemma}
\begin{proof}
Every candidate on the right-hand side represents a walk in $G_b$. Conversely, consider a shortest path $P$ in $G_b$. If $P$ avoids $S_b$, it lies entirely in one child component. If $P$ intersects $S_b$, let $x$ and $y$ be its first and last encountered separator vertices. The subpaths before $x$ and after $y$ lie in single child components and contain no separator-internal edges; subpath optimality guarantees that their lengths sum exactly to $d_b$.
\end{proof}

\paragraph{Noisy reconstruction with two simultaneous invariants.}
Suppose every shortcut at node $b$ is estimated by $\widehat\sigma_b(x,y)$ with $|\widehat\sigma_b(x,y) - d_b(x,y)| \le \alpha_b$. At each leaf, let $\widehat d_b^{\rm leaf}$ denote the released local metric with the same error bound.

We maintain two estimators bottom-up:
\begin{itemize}[leftmargin=*]
  \item \textbf{Boundary estimator $\widehat B_b(s,y)$} for $s \in V_b, y \in A_b \cup S_b$: at a leaf, $\widehat B_b := \widehat d_b^{\rm leaf}$; at an internal node,
  \begin{equation}\label{eq:boundary-estimator}
    \widehat B_b(s,y) := \min\left\{ \min_{c\in\mathcal C(b)} \widehat B_c(s,y),\; \min_{c\in\mathcal C(b), x\in S_b} \bigl( \widehat B_c(s,x) + \widehat\sigma_b(x,y) \bigr) \right\}.
  \end{equation}
  \item \textbf{Arbitrary estimator $\widehat A_b(s,t)$} for all $s,t \in V_b$: at a leaf, $\widehat A_b := \widehat d_b^{\rm leaf}$; at an internal node,
  \begin{equation}\label{eq:arbitrary-estimator}
    \widehat A_b(s,t) := \min\left\{ \min_{c\in\mathcal C(b)} \widehat A_c(s,t),\; \min_{c,c'\in\mathcal C(b), x,y\in S_b} \bigl( \widehat B_c(s,x) + \widehat\sigma_b(x,y) + \widehat B_{c'}(t,y) \bigr) \right\}.
  \end{equation}
\end{itemize}
For each node $b$, define $T_b := \max_{P: b \leadsto \ell} \sum_{a \in P} \alpha_a$ over all paths from $b$ to leaves $\ell$.

\begin{theorem}[Separator reconstruction invariants]\label{thm:separator-reconstruct}
Whenever shortcut estimates satisfy $|\widehat\sigma_b - d_b| \le \alpha_b$, every node $b$ satisfies:
\begin{align}
  |\widehat B_b(s,y) - d_b(s,y)| &\le T_b && (s\in V_b,\ y\in A_b\cup S_b), \label{eq:B-invariant} \\
  |\widehat A_b(s,t) - d_b(s,t)| &\le 2T_b && (s,t\in V_b). \label{eq:A-invariant}
\end{align}
In particular, if the decomposition has depth $K$ and depth-$j$ shortcut error is bounded by $\alpha_j$, the root APSD error is at most $2\sum_{j=0}^K \alpha_j$.
\end{theorem}
\begin{proof}
We induct upward from the leaves. At leaves, both bounds hold with error $\alpha_b = T_b$.
For an internal node $b$, let $T_{\max} := \max_{c\in\mathcal C(b)} T_c$, so $T_b = \alpha_b + T_{\max}$. In \eqref{eq:boundary-estimator}, direct-child candidates incur error $\le T_{\max}$, while separator candidates incur error $\le T_{\max} + \alpha_b = T_b$. Taking the minimum verifies \eqref{eq:B-invariant}. 
In \eqref{eq:arbitrary-estimator}, direct-child candidates incur error $\le 2T_{\max}$, while separator candidates combine two child boundary estimates and one shortcut, incurring error at most $T_c + \alpha_b + T_{c'} \le 2T_{\max} + \alpha_b \le 2T_b$, verifying \eqref{eq:A-invariant}.
\end{proof}

\subsubsection{The separator compiler and planar APSD}

\begin{theorem}[Separator compiler]\label{thm:separator-compiler}
Suppose a public separator decomposition has height $K$, maximum separator size $p$, and leaves of size $\le c_0$. There is an $(\eps,\del)$-DP mechanism releasing all-pairs shortest paths with error:
\begin{equation}\label{eq:separator-composition-general}
  O\!\left( \frac{(K+1)^2\sqrt{p(K+1)+c_0}}{\eps} \exp\!\bigl(O(\sqrt{\log(p(K+1)+c_0+2)})\bigr) \polylog\!\left(m,n,K,\frac1\del,\frac1\beta\right) \right).
\end{equation}
When $K=O(\log n)$ and $c_0=O(1)$, this error is $\frac{p^{1/2+o(1)}}{\eps}\polylog(m,n,1/\del,1/\beta)$.
\end{theorem}
\begin{proof}
Let $N_{\mathcal T} = \operatorname{poly}(n)$ be the total number of connected instances in the decomposition. At each depth $j \in \{0, \dots, K\}$, we allocate privacy budget $(\eps/(K+1), \del/(K+1))$ and failure probability $\beta/N_{\mathcal T}$ to each node. By Lemma~\ref{lem:level-disjoint}, pieces at the same depth have pairwise edge-disjoint subgraphs. Parallel composition (Lemma~\ref{lem:block-composition}) ensures that each depth is $(\eps/(K+1), \del/(K+1))$-DP; basic composition across the $K+1$ depths gives $(\eps,\del)$-DP.

Each node instance involves at most $h_{\rm sep} = p(K+1) + c_0$ terminal endpoints. Releasing these shortcuts via Lemma~\ref{lem:terminal-list} incurs uniform local error $\alpha = \widetilde O((K+1)\sqrt{h_{\rm sep}}/\eps \cdot \exp(O(\sqrt{\log h_{\rm sep}})))$. By Theorem~\ref{thm:separator-reconstruct}, the root error is at most $2(K+1)\alpha$, proving \eqref{eq:separator-composition-general}.
\end{proof}

\begin{lemma}[Balanced planar decomposition \cite{LiptonTarjan1979}]\label{lem:planar-decomposition}
Every $n$-vertex planar graph admits a recursive balanced separator decomposition of depth $K = O(\log n)$ with separator size $p = O(\sqrt n)$ and leaves of size $O(1)$, computable in polynomial time.
\end{lemma}

\begin{proof}[Proof of Theorem~\ref{thm:intro-planar-upper}]
We apply Lemma~\ref{lem:planar-decomposition} and Theorem~\ref{thm:separator-compiler} with $p = O(\sqrt n)$ and $K = O(\log n)$. The effective terminal count is $h_{\rm sep} = O(\sqrt n \log n)$, giving $\sqrt{h_{\rm sep}} = n^{1/4}\polylog(n)$. Substituting this into \eqref{eq:separator-composition-general} yields simultaneous error $n^{1/4+o(1)}/\eps$, completing the proof of Theorem~\ref{thm:intro-planar-upper}.
\end{proof}

\begin{corollary}[Recursively separable and bounded-treewidth graphs]\label{cor:recursive-separable}
Any public graph family admitting a balanced separator decomposition of depth $O(\log n)$ and separator size $p$ admits an $(\eps,\del)$-DP APSD mechanism with error $\frac{p^{1/2+o(1)}}{\eps}\polylog(m,n,1/\del,1/\beta)$. In particular, graphs with treewidth at most $t$ admit error $\frac{(t+1)^{1/2+o(1)}}{\eps}\polylog(m,n,1/\del,1/\beta)$.
\end{corollary}

\begin{corollary}[Finite-depth planar exponents]\label{cor:fixed-planar}
For every fixed integer $J\ge1$, using the $J$-level terminal mechanism (Proposition~\ref{thm:fixed-depth}) yields planar APSD error $\widetilde O_J(n^{1/4+1/(4J+4)}/\eps)$.
\end{corollary}

\section{Applications to Steiner Trees and \texorpdfstring{$p$}{p}-Medians}\label{sec:applications}

In Section~\ref{sec:distance-estimation}, we specialized our recursive algorithm (Algorithm~\ref{alg:recursive-driver}) to pairwise distances ($k=2$). Here, we extend the underlying edge-decomposition framework (Section~\ref{app:general-proof}) to higher-arity combinatorial objectives. In particular, we instantiate Theorem~\ref{lem:general-release} for two classical graph optimization problems: minimum Steiner trees (Theorem~\ref{thm:intro-steiner}) and $p$-median facility location (Theorem~\ref{thm:intro-median}).

\subsection{Private Steiner-tree value release (Proof of Theorem~\ref{thm:intro-steiner})}\label{sec:steiner}

Fix a constant integer $k\ge2$. For any terminal tuple $S = (s_1, \dots, s_r)$ with $2 \le r \le k$, let $\ST_w(S)$ denote the minimum weight of a connected subgraph spanning all distinct vertices in $S$, where intermediate Steiner vertices may be chosen arbitrarily from the full graph $V$. We define $F_w(S) := \ST_w(S)$, treating singleton queries ($r=1$) as known constants of value zero. 
The candidate set $\mathcal P(S)$ consists of all trees spanning $S$. Because any minimal tree uses each edge at most once ($\nu_e(P) \in \{0,1\}$), the objective satisfies condition (A1) of Definition~\ref{def:edge-decomposable}.

For any edge $e=ab$ and any terminal set $S$ with at least two distinct vertices, we define the surrogate upper bound:
\begin{equation}\label{eq:steiner-hub}
  H_e(S;w) := \min_{\varnothing \ne A \subsetneq S} \bigl\{ \ST_w(A \cup \{a\}) + w_e + \ST_w((S \setminus A) \cup \{b\}) \bigr\}.
\end{equation}
Both orientations of $e$ are naturally captured by substituting $A$ with $S \setminus A$. If $S$ contains repeated terminal entries, all identical vertices are kept on the same side of the partition, which preserves a valid public partition.

\begin{lemma}[Steiner decomposition]\label{lem:steiner-decomposition}
The surrogate upper bounds in \eqref{eq:steiner-hub} satisfy the domination and exactness conditions of Definition~\ref{def:edge-decomposable}. Moreover, each child query inherits at most $|S|-1 \le k-1$ original terminals and receives one edge endpoint.
\end{lemma}

\begin{proof}
For any non-empty proper subset $A \subsetneq S$, the union of any tree spanning $A \cup \{a\}$, the edge $e = ab$, and any tree spanning $(S \setminus A) \cup \{b\}$ forms a connected subgraph spanning $S$. Pruning cycles and non-terminal leaves cannot increase edge weight, which establishes domination: $H_e(S;w) \ge \ST_w(S)$.

For exactness, suppose every optimal Steiner tree for $S$ uses edge $e$ (i.e., $F_w^{\neg e}(S) > F_w(S)$). Let $T^*$ be an optimal Steiner tree for $S$ with all non-terminal leaves pruned. Tree $T^*$ must still contain $e$. Removing edge $e$ partitions $T^*$ into exactly two connected components $T_a$ and $T_b$ containing $a$ and $b$, respectively. Since non-terminal leaves were pruned, both components contain original terminals. Setting $A := S \cap V(T_a)$, we have $\varnothing \ne A \subsetneq S$. The two components $T_a$ and $T_b$ are valid Steiner trees spanning $A \cup \{a\}$ and $(S \setminus A) \cup \{b\}$, respectively, and their costs sum to $c_w(T^*) - w_e$. Hence, $H_e(S;w) \le c_w(T_a) + w_e + c_w(T_b) = \ST_w(S)$. Combined with domination, this proves $H_e(S;w) = \ST_w(S)$.
Finally, because $\varnothing \ne A \subsetneq S$, each child query contains at most $|S|-1$ original terminals alongside one edge endpoint, verifying condition (A2).
\end{proof}

\begin{proof}[Proof of Theorem~\ref{thm:intro-steiner}]
By Lemma~\ref{lem:steiner-decomposition}, the Steiner-tree value family satisfies Definition~\ref{def:edge-decomposable}. We instantiate Theorem~\ref{lem:general-release} with the public workload $\mathcal Q = \bigcup_{r=2}^k \binom{U}{r}$, where each subset is listed in canonical public order.

For polynomial-time tractability, exact Steiner values can be computed by the Dreyfus--Wagner algorithm~\cite{DreyfusWagner1971}; alternatively, notice that for fixed constant $k$, an optimal Steiner tree on $r \le k$ terminals has at most $r-2$ Steiner vertices of degree $\ge 3$. Suppressing degree-$2$ non-terminal paths, every pruned Steiner tree is topologically represented by at most $r-2$ branching vertices in $V$ connected by shortest paths. Enumerating all $\binom{n}{\le k-2}$ possible Steiner branching sets and all $O_k(1)$ tree topologies prices each candidate via all-pairs shortest paths, which computes $\ST_w(S)$ exactly in $n^{O(k)}$ time. Similarly, evaluating $\mathcal D_e(S)$ requires enumerating at most $2^k$ partitions per edge. Theorem~\ref{lem:general-release} thus guarantees polynomial-time private release with error $\mathcal E_k(h;\eps,\del,\beta) = h^{(k-1)/2+o(1)}/\eps$.
\end{proof}

\subsection{Private \texorpdfstring{$p$}{p}-median value release (Proof of Theorem~\ref{thm:intro-median})}\label{sec:median}

Fix a public client count $k \ge 2$ and facility budget $1 \le p \le k$. We first focus on the non-trivial regime $k \ge 3$ and $p < k$. We define a composite query family containing queries of arities $2$ and $k$:
\begin{equation}\label{eq:median-family}
  F_w(S) :=
  \begin{cases}
    d_w(s_1, s_2), & \text{if } |S| = 2,\\
    \Med_{p,w}(S), & \text{if } |S| = k.
  \end{cases}
\end{equation}
For length-$2$ queries, solutions are simple paths with unit edge multiplicity ($\nu_e \in \{0,1\}$). For length-$k$ client tuples, a feasible solution chooses at most $p$ facility vertices in $V$ and routes each client $s_j$ to an open facility via a simple service path. An edge can be charged at most once per client, bounding the maximum edge multiplicity by $\nu_e \le k$ and satisfying condition (A1).

For a client tuple $S = (s_1, \dots, s_k)$ and an edge $e = ab$, let $S^{j \leftarrow b}$ denote the tuple obtained by replacing the $j$-th client with vertex $b$. We define the surrogate upper bound:
\begin{equation}\label{eq:median-hub}
  H_e(S;w) := \min_{1 \le j \le k} \min \left\{
    d_w(s_j, a) + w_e + \Med_{p,w}(S^{j \leftarrow b}),\;
    d_w(s_j, b) + w_e + \Med_{p,w}(S^{j \leftarrow a})
  \right\}.
\end{equation}
Because the $p$-median objective is invariant under client permutations, the relocated endpoint can be positioned canonically.

\begin{lemma}[Median decomposition]\label{lem:median-decomposition}
The composite query family in \eqref{eq:median-family} satisfies Definition~\ref{def:edge-decomposable}. In particular, \eqref{eq:median-hub} attains exact equality whenever forbidding $e$ strictly increases $\Med_{p,w}(S)$.
\end{lemma}

\begin{proof}
Pairwise distance queries ($r=2$) decompose into two distance queries as established in Section~\ref{sec:terminal}. For a length-$k$ query, the two child queries in the first branch of \eqref{eq:median-hub} are the length-$2$ distance query $(s_j, a)$ and the length-$k$ median query $S^{j \leftarrow b}$. Both child queries belong to the family \eqref{eq:median-family}.

To show domination, take an optimal solution for the relocated tuple $S^{j \leftarrow b}$ with open facility set $A^* \subseteq V$ ($|A^*| \le p$). Serving the original client $s_j$ via a shortest path to $a$, traversing $e=ab$, and concatenating the assigned service path from $b$ to $A^*$ yields a valid $s_j$--$A^*$ walk. Shortening cycles cannot increase cost, producing a valid service path for $s_j$ with the same facility set $A^*$. This verifies $H_e(S;w) \ge \Med_{p,w}(S)$.

For exactness, suppose every optimal solution for $S$ requires edge $e$. Select an optimal solution and a client $s_j$ whose service path traverses $e$, say from $a$ to $b$. The prefix from $s_j$ to $a$ is a valid $s_j$--$a$ walk, while the remaining service paths alongside the suffix from $b$ to the facility form a feasible assignment for $S^{j \leftarrow b}$ using the identical facility set. The sum of child costs and $w_e$ is at most the original optimum, which implies $H_e(S;w) = \Med_{p,w}(S)$.

Finally, the distance child contains $1$ original client and endpoint $a$, while the median child contains the remaining $k-1$ original clients and endpoint $b$, keeping the facility budget at $p$.
\end{proof}

\begin{proof}[Proof of Theorem~\ref{thm:intro-median}]
For $k \ge 3$ and $p < k$, we apply Theorem~\ref{lem:general-release} to family \eqref{eq:median-family} over candidate set $U$ with workload $\mathcal Q = U^k$. Exact evaluation runs in $n^{O(k)}$ time by enumerating all $\binom{n}{\le p}$ facility configurations in $V$ and assigning each client to its closest facility via all-pairs shortest paths. 

For the remaining cases:
\begin{itemize}[noitemsep,topsep=2pt]
  \item If $p \ge k$, the value is identically zero (facilities can be co-located at each distinct client), which is released with zero privacy cost.
  \item If $k = 2$ and $p = 1$, by the triangle inequality, placing a facility at either $s_1$ or $s_2$ gives
  \[
    \Med_{1,w}((s_1,s_2)) = \min_{a\in V} \bigl(d_w(s_1,a) + d_w(s_2,a)\bigr) = d_w(s_1,s_2).
  \]
  This reduces to pairwise distance estimation, which is covered directly by Corollary~\ref{thm:intro-terminal}.
\end{itemize}
This completes the proof of Theorem~\ref{thm:intro-median}.
\end{proof}

\subsection{Comparison with basic additive noise mechanism and full-metric baselines}\label{sec:value-baselines}

We now place our results in context by comparing Theorems~\ref{thm:intro-steiner} and \ref{thm:intro-median} against natural alternatives: direct Gaussian output perturbation, Laplace input perturbation, and postprocessing full private distance matrices.

\begin{proposition}[Direct perturbation baselines]\label{prop:direct-baselines}
For any constant $k$, the complete workload of size-$k$ Steiner or $p$-median values over $h$ terminals admits simultaneous additive error:
\begin{enumerate}[label=(\alph*),noitemsep,topsep=2pt]
  \item $\widetilde O_k(h^{k/2}/\eps)$ via Gaussian output perturbation; and
  \item $\widetilde O_k(n/\eps)$ via Laplace edge-weight input perturbation.
\end{enumerate}
\end{proposition}

\begin{proof}
There are $O_k(h^k)$ queries. Under single-edge adjacency, modifying one edge changes a Steiner value by at most $1$ and a $k$-client median value by at most $k$. The $\ell_2$-sensitivity of the full query vector is therefore $O_k(h^{k/2})$. Releasing the vector via the Gaussian mechanism (Lemma~\ref{lem:gaussian-mechanism}) with the Gaussian tail bound (Lemma~\ref{lem:noise-tails}) establishes claim (a).

For claim (b), adding independent $\Lap(1/\eps)$ noise to each edge weight and clipping at zero satisfies $\eps$-DP. With probability at least $1-\beta$, every edge weight is perturbed by at most $b := \frac{1}{\eps}\log(m/\beta)$. Because any minimal Steiner tree contains at most $n-1$ edges and a median solution uses at most $k(n-1)$ edges across its $k$ service paths, perturbing all edge weights changes every candidate solution by at most $(n-1)b$ and $k(n-1)b$, respectively, establishing claim (b).
\end{proof}

\begin{proposition}[Postprocessing a private distance matrix]\label{prop:metric-postprocessing}
Suppose a private mechanism releases an all-pairs distance matrix $\widehat d$ satisfying $\max_{u,v\in V}|\widehat d(u,v) - d_w(u,v)| \le \alpha$. For any constant $k$, polynomial-time postprocessing produces:
\begin{enumerate}[label=(\alph*),noitemsep,topsep=2pt]
  \item Steiner value estimates with error at most $(2k-3)\alpha$ for all subsets of size $\le k$; and
  \item $p$-median value estimates with error at most $k\alpha$ for all client tuples of size $k$.
\end{enumerate}
The matrix $\widehat d$ is not required to satisfy the triangle inequality.
\end{proposition}

\begin{proof}
For a Steiner query $S$ with $|S| \le k$, we evaluate the finite topology enumeration described in the proof of Theorem~\ref{thm:intro-steiner}. Each compressed tree topology contains at most $2|S|-3 \le 2k-3$ edges. Replacing exact distances with $\widehat d$ perturbs the cost of each candidate topology by at most $(2k-3)\alpha$. Evaluating the minimum over all topologies preserves this error.

For a median query $S = (s_1, \dots, s_k)$, we evaluate $\min_{A \subseteq V, |A| \le p} \sum_{j=1}^k \min_{a \in A} \widehat d(s_j, a)$. Each client's service distance is perturbed by at most $\alpha$, accumulating an overall error of at most $k\alpha$ across the $k$ clients. Privacy is preserved by postprocessing (Lemma~\ref{lem:postprocess}).
\end{proof}

\paragraph{Combined guarantees and the role of candidate terminal size.}
Plugging prior unrestricted-weight APSD mechanisms \cite{ChenEtAl2023APSD, FanLiLi2022APSD} into Proposition~\ref{prop:metric-postprocessing} yields error $\widetilde O_k(\sqrt n/\eps)$. Postprocessing our new APSD mechanisms (Theorems~\ref{thm:intro-general} and \ref{thm:intro-planar-upper}) yields improved full-metric alternatives of $n^{1/3+o(1)}/\eps$ on general graphs and $n^{1/4+o(1)}/\eps$ on planar graphs.

Because all these bounds are public, one can take the public minimum of our APSD bound and postprocessing (Lemma~\ref{lem:postprocess}), obtaining combined guarantees of:
\begin{equation}\label{eq:combined-values}
  \text{Error}_{\ST},\; \text{Error}_{\Med} \le \frac{1}{\eps} \cdot
  \begin{cases}
    \min\bigl\{ h^{(k-1)/2+o(1)},\; n^{1/3+o(1)} \bigr\}, & \text{for general graphs}, \\
    \min\bigl\{ h^{(k-1)/2+o(1)},\; n^{1/4+o(1)} \bigr\}, & \text{for planar graphs}.
  \end{cases}
\end{equation}
Our direct mechanisms (Theorems~\ref{thm:intro-steiner} and \ref{thm:intro-median}) improve upon full-metric postprocessing whenever the terminal set is sub-polynomial relative to the host graph size, namely when $h \le n^{2/(3(k-1)) - \gamma}$ for general graphs and $h \le n^{1/(2(k-1)) - \gamma}$ for planar graphs (for any constant $\gamma > 0$).

\paragraph{Separating terminal distance release from combinatorial values.}
It is worth emphasizing that releasing terminal distances (instead of the all-pair distances in the full graph) alone is insufficient to reconstruct Steiner or median values. Consider three terminals forming a triangle where all three edge weights are $2L$, connected to a central fourth vertex by edges of weight $w_0 \in \{L, 2L\}$. For either choice of $w_0$, the pairwise terminal distance between every pair remains exactly $2L$. However, the optimal $3$-terminal Steiner tree value and the $3$-client $1$-median value are both $3L$ when $w_0 = L$ (routing through the central vertex), but jump to $4L$ when $w_0 = 2L$. Thus, any mechanism restricted solely to terminal distances cannot estimate these optimization values within an additive error independent of the weight scale $L$, showing the need for additional information such as the full metric (Proposition~\ref{prop:metric-postprocessing}) or a direct mechanism such as ours.

\section{Discussion and Future Directions}\label{sec:scope}

Our recursive edge-decomposition framework yields the first sub-$\sqrt{n}$ purely additive errors for unrestricted-weight private APSD on general and planar graphs under single-edge adjacency: $n^{1/3+o(1)}/\eps$ on general graphs and $n^{1/4+o(1)}/\eps$ on planar graphs, whose polynomial exponent is optimal for constant privacy parameters, alongside improved rates for multi-terminal Steiner trees and $p$-median values. Beyond these specific guarantees, we highlight two natural open directions.

\begin{enumerate}
  \item \textbf{Closing the general-graph APSD gap.} While our planar exponent $1/4$ is tight up to subpolynomial factors, the complexity of general-graph APSD remains open between our $n^{1/3+o(1)}/\eps$ upper bound and the $\widetilde\Omega(n^{1/4})$ discrepancy lower bound implied by Bodwin et al.~\cite{BodwinEtAl2024}. Closing this gap, for example by bypassing the $O(n/L)$ hop error via multi-scale shortcutting, is a key open problem. Unique-shortest-path systems have hereditary discrepancy $\widetilde O(n^{1/4})$~\cite[Theorems~5.2 and~5.6]{BodwinEtAl2026Full}, so raising the lower-bound exponent requires a technique beyond fixed-path discrepancy.
  \item \textbf{Single-source shortest distances (SSSD).} Current private distance mechanisms treat SSSD through the lens of all-pairs algorithms. However, single-source queries form a rooted tree rather than an unconstrained $H \times H$ Cartesian product, meaning the influence of any critical edge is strictly confined to its descendant subtree. Adapting our edge-covering and certified correction to rooted path trees could potentially circumvent the $\Theta(h)$ shortcut barrier, paving the way toward SSSD error bounds well below $n^{1/3}/\eps$.
\end{enumerate}

\bibliographystyle{alpha}
\bibliography{privacy}
\newpage
\appendix
\section{The Planar Lower Bound}\label{sec:lower}
Here, we show the following lower bound using the planar vertex-discrepancy
construction of Bodwin et al.~\cite[Theorem~6.1 and Lemma~6.10]{BodwinEtAl2026Full},
the reduction of Chen et al.~\cite[Lemma~4.1]{ChenEtAl2023APSD}, and the standard
discrepancy lower bound for private linear queries~\cite{muthukrishnan2012optimal}. 
\begin{theorem}[Planar lower bound]
\label{thm:intro-planar-lower}\label{thm:planar-lower}
There are constants $\eps_0,\del_0,\beta_0,c>0$, a constant $c_0$, and infinitely
many $n$ for which an $n$-vertex planar public topology satisfies the following:
no $(\eps_0,\del_0)$-DP APSD mechanism has worst-case additive error below
$c\,n^{1/4}/\log^{c_0}n$ with success probability at least $1-\beta_0$.
\end{theorem}
The reduction from linear queries to APSD, including its scaling step, is due to
Chen et al.~\cite[Lemma~4.1]{ChenEtAl2023APSD}. Bodwin et al. state the resulting
APSD lower bound for general graphs~\cite[Corollary~9.1]{BodwinEtAl2026Full};
we check below that the hard instance can be kept planar.

We first transfer the planar vertex-discrepancy construction to edges, then
import the private linear-query lower bound.

\begin{theorem}[Planar shortest-path edge discrepancy]\label{thm:external-path-disc}
There is an infinite family of $N$-vertex undirected planar weighted graphs
with a family of unique shortest paths whose path--edge incidence matrices $A_N$ satisfy
\[
 \herdisc(A_N)
 \ge
 c\,\frac{N^{1/4}}{\log^{c_0}N}
\]
for universal constants $c>0$ and $c_0$.
\end{theorem}
\begin{proof}
Use the planar drawing and designated unique shortest paths from
\cite[Section~6, Theorem~6.1 and Lemma~6.10]{BodwinEtAl2026Full}.
The drawing has no vertical edges, the designated paths are $x$-monotone,
and their vertex-incidence matrix $A^v$ has
$\herdisc(A^v)=\Omega(N^{1/4}/\log^2 N)$.
Apply the ordered vertex split of~\cite[Lemma~4.1]{ChenEtAl2023APSD}
along the $x$-order: replace each vertex $v$ by $v_{\rm in},v_{\rm out}$
joined by a zero-weight edge $e_v$; attach edges from the left to
$v_{\rm in}$ and edges to the right to $v_{\rm out}$, retaining their weights.
The left and right incidences are consecutive in the rotation at $v$,
so this split preserves planarity and doubles the number of vertices.

Each designated path from $s$ to $t$, oriented left to right, lifts to a path
from $s_{\rm in}$ to $t_{\rm out}$ that uses $e_v$ exactly when the original
path contains $v$. It remains uniquely shortest: contracting the split edges
projects any competing path to an original walk of the same weight. The
original construction has positive edge weights, so a projected walk with a
cycle is strictly longer than a shortest path; a projected simple path other
than the designated path is longer by uniqueness. Finally, the designated
$x$-monotone path has only one simple lift between these endpoints.
Thus the new path--edge matrix restricted to the columns $e_v$ is exactly
$A^v$, and its hereditary discrepancy is at least $\herdisc(A^v)$.
Renaming the doubled vertex count proves the claim with $c_0=2$.
\end{proof}

\begin{theorem}[Private linear-query discrepancy lower bound
{\cite[Corollary~1 and Lemma~5]{muthukrishnan2012optimal}}]\label{thm:external-dp-disc}
There are constants $\eps_0,\del_0,\beta_0,c_1>0$ such that, for every
$0$--$1$ matrix $A$ with $d$ columns, no
$(\eps_0,\del_0)$-DP mechanism answering $Ax$ under unit coordinate adjacency can
have $\ell_\infty$ error below
\[
 c_1\,\frac{\herdisc(A)}{\log(d+2)}
\]
with success probability at least $1-\beta_0$ on every Boolean input.
\end{theorem}

We use the scaling argument of~\cite[Lemma~4.1]{ChenEtAl2023APSD} to transfer
the edge-incidence workload to distances on the same graph.

\begin{lemma}[Stable shortest-path encoding]\label{lem:stable-encoding}
Let $G_0=(V,E,w^0)$ be a weighted graph and let
$\Pi=\{\pi_i\}$ be a finite family of unique shortest paths, with edge
incidence matrix $A$.  There is a public scale $M>0$ such that, for every
$x\in\{0,1\}^{E}$, the nonnegative weights
\[
 w^x_e=Mw^0_e+x_e
\]
satisfy
\[
 d_{w^x}(s_i,t_i)
 =
 M\,d_{w^0}(s_i,t_i)+(Ax)_i
\]
for every designated path $\pi_i$.  Moreover, neighboring bit vectors give
neighboring edge-weight vectors, and the topology is unchanged.
\end{lemma}

\begin{proof}
For every designated pair having an alternative simple path, uniqueness and
finiteness give a positive gap between $\pi_i$ and the second-best simple path; assign
an arbitrary positive gap to a pair having no alternative simple path.  Let
$\Delta>0$ be the minimum of these values over all designated pairs.  Take
$M>(|E|+1)/\Delta$.  For any alternative simple path $P\ne\pi_i$,
\[
 \begin{aligned}
 w^x(P)-w^x(\pi_i)
 &=
 M\bigl(w^0(P)-w^0(\pi_i)\bigr)
 +\sum_{e\in P}x_e-\sum_{e\in\pi_i}x_e\\
 &\ge M\Delta-|E|>0.
 \end{aligned}
\]
Thus every $\pi_i$ remains the unique shortest path for every private input
$x$, and its length has the displayed form.  Changing one coordinate of $x$
changes one edge weight by one.
\end{proof}

\begin{proof}[Proof of Theorem~\ref{thm:intro-planar-lower}]
Take the planar graph and path system from Theorem~\ref{thm:external-path-disc}.  By the definition of hereditary discrepancy,
there is a restriction to a set of edge columns $Y$ whose incidence matrix
$A_Y$ has discrepancy equal to $\herdisc(A_N)$.  In particular,
$\herdisc(A_Y)\ge\disc(A_Y)=\herdisc(A_N)$. Then we apply
Lemma~\ref{lem:stable-encoding}, using private bits only on edges in $Y$ and fixing
the remaining perturbations to zero.

If an APSD mechanism had error $\alpha$ on this public planar topology, then
running it on $w^x$ and subtracting the public constants
$M d_{w^0}(s_i,t_i)$ would answer the linear workload $A_Yx$ with the same
$\ell_\infty$ error.  Privacy is preserved because one changed bit changes
one edge weight by one; subtracting public constants preserves privacy by
Lemma~\ref{lem:postprocess}. Finally, by Theorem~\ref{thm:external-dp-disc},
\[
 \alpha
 \ge
 c_1\frac{\herdisc(A_N)}{\log(|E|+2)}
 \ge
 c'\frac{N^{1/4}}{\log^{c_0'}(N+2)},
\]
where planarity gives $|E|=O(N)$ and $c_0'=c_0+1=3$ after changing constants.
\end{proof}
\end{document}